\pdfoutput=1
\documentclass[sigconf,10pt,nonacm]{acmart}
\usepackage{subcaption}
\usepackage{pifont}
\usepackage{hyperref}
\usepackage{enumitem}
\usepackage{xcolor}
\usepackage{colortbl}
\usepackage{makecell}
\usepackage{algorithm}
\usepackage{graphicx}
\usepackage{multirow}
\newcommand{\cmark}{\textcolor{green!60!black}{\ding{51}}}  %
\newcommand{\xmark}{\textcolor{red}{\ding{55}}}             %
\definecolor{myblue}{RGB}{79,173,234}

\AtBeginDocument{%
  }

\setcopyright{none}

\newcommand{\sysname}{\textit{HemoMap}}

\newcommand{\squishlist}{\begin{itemize}[itemsep=0pt,parsep=0pt,topsep=1pt,partopsep=0pt,leftmargin=0em, itemindent=1em,labelwidth=1em,labelsep=0.5em]}
\newcommand{\squishend}{\end{itemize}}
\newcommand{\squishenum}{
  \begin{enumerate}[
    label=\textbf{(\arabic*)},
    wide=0pt,
    labelsep=0.5em,
    itemsep=0pt, parsep=0pt, topsep=1pt, partopsep=0pt,
    listparindent=0pt
  ]}

\newcommand{\squishsubenum}{%
  \begin{enumerate}[
    label=\textbf{(\alph*)},
    itemsep=1pt,parsep=2pt,topsep=0pt,partopsep=0pt,
    leftmargin=0pt,
    labelindent=0pt,
    itemindent=0pt,
    labelsep=0.5em,
    listparindent=0pt
  ]}

\newcommand{\squishenumend}{\end{enumerate}}

\newcommand{\ssquishlist}{%
  \begin{itemize}[
    label={},
    itemsep=1pt,parsep=2pt,topsep=3pt,partopsep=0pt,
    leftmargin=0pt,
    labelindent=0pt,
    itemindent=0pt,
    labelsep=0.5em,
    listparindent=0pt
  ]}

\newcommand{\ssquishsublist}{%
  \begin{itemize}[
    label={},
    itemsep=1pt,parsep=2pt,topsep=0pt,partopsep=0pt,
    leftmargin=0pt,
    labelindent=0pt,
    itemindent=0pt,
    labelsep=0.5em,
    listparindent=0pt
  ]}

\newcommand{\ssquishend}{\end{itemize}}
\setcitestyle{numbers,sort&compress}

\AtBeginDocument{%
  \setlength{\abovedisplayskip}{0pt plus 1pt minus 1pt}%
  \setlength{\belowdisplayskip}{0pt plus 1pt minus 1pt}%
  \setlength{\abovedisplayshortskip}{-2pt plus 1pt}%
  \setlength{\belowdisplayshortskip}{0pt plus 1pt}}
\makeatletter
\let\orig@startsection\@startsection
\renewcommand{\@startsection}[6]{%
  \ifnum#2<3
    \def\scaled@startsection{\orig@startsection{#1}{#2}{#3}{\glueexpr(#4)*11/20\relax}{\glueexpr(#5)*3/5\relax}{#6}}%
  \else
    \def\scaled@startsection{\orig@startsection{#1}{#2}{#3}{\glueexpr(#4)*1/2\relax}{#5}{#6}}%
  \fi
  \scaled@startsection}
\makeatother
\begin{document}

\title{Transforming Touchscreens into Blood Flow Cameras}

\begin{abstract}
{\sysname} uniquely transforms commodity tablet touchscreens into \textit{blood flow cameras} that image blood flow across the hand. It consists of two complementary sensing subsystems: {\bf (1)} the capacitive touchscreen, which produces a spatiotemporal map of blood flow and pulse waveforms; and {\bf (2)} the tablet's internal temperature sensors beneath the display, which reconstructs a regional thermal map of hand temperature reflecting slower changes in blood flow. Central to our thermal sensing approach is a thermal transfer function that analytically models how heat from the hand propagates through the display to the internal sensors, accounting for hand contact area and the tablet's initial temperature, which reflects ambient conditions and heat from running apps. Across 22 participants, our system detects reduced blood flow across fingers with an accuracy of 97\%, and captures physiologically expected changes in response to arterial occlusion and temperature perturbation. Our reconstructed thermal maps achieve an area-weighted mean absolute error of 0.85~$^\circ$C. Finally, our system estimates heart rate at a mean absolute error of 0.73 bpm, and reconstructs pulse morphology with a cross-user correlation of 0.9. \par
{\centering
\textbf{Video: \href{https://youtu.be/qUYaxJSbCTY}{\textcolor{blue}{https://youtu.be/qUYaxJSbCTY}}}\par}\vspace{-6pt}
\end{abstract}

\ccsdesc[500]{Human-centered computing~Ubiquitous and mobile computing systems and tools}

\keywords{Capacitive sensing, Pulse imaging, Thermal sensing, Peripheral blood flow, Mobile health, Ubiquitous computing}

\author{Siqi Zhang$^{1}$, Anika Sharma$^{2}$, Mayank Goel$^{1}$, Justin Chan$^{1}$}
\affiliation{\institution{$^{1}$Carnegie Mellon University, USA \quad $^{2}$Harvey Mudd College, USA}\country{}}
\email{\{siqizhang, mayankgoel, justinchan\}@cmu.edu, aniksharma@g.hmc.edu}

\renewcommand{\authors}{Siqi Zhang, Anika Sharma, Mayank Goel, and Justin Chan}
\renewcommand{\shortauthors}{Zhang et al.}

\maketitle

\begin{figure}
\centering
\includegraphics[keepaspectratio, width=.84\linewidth]{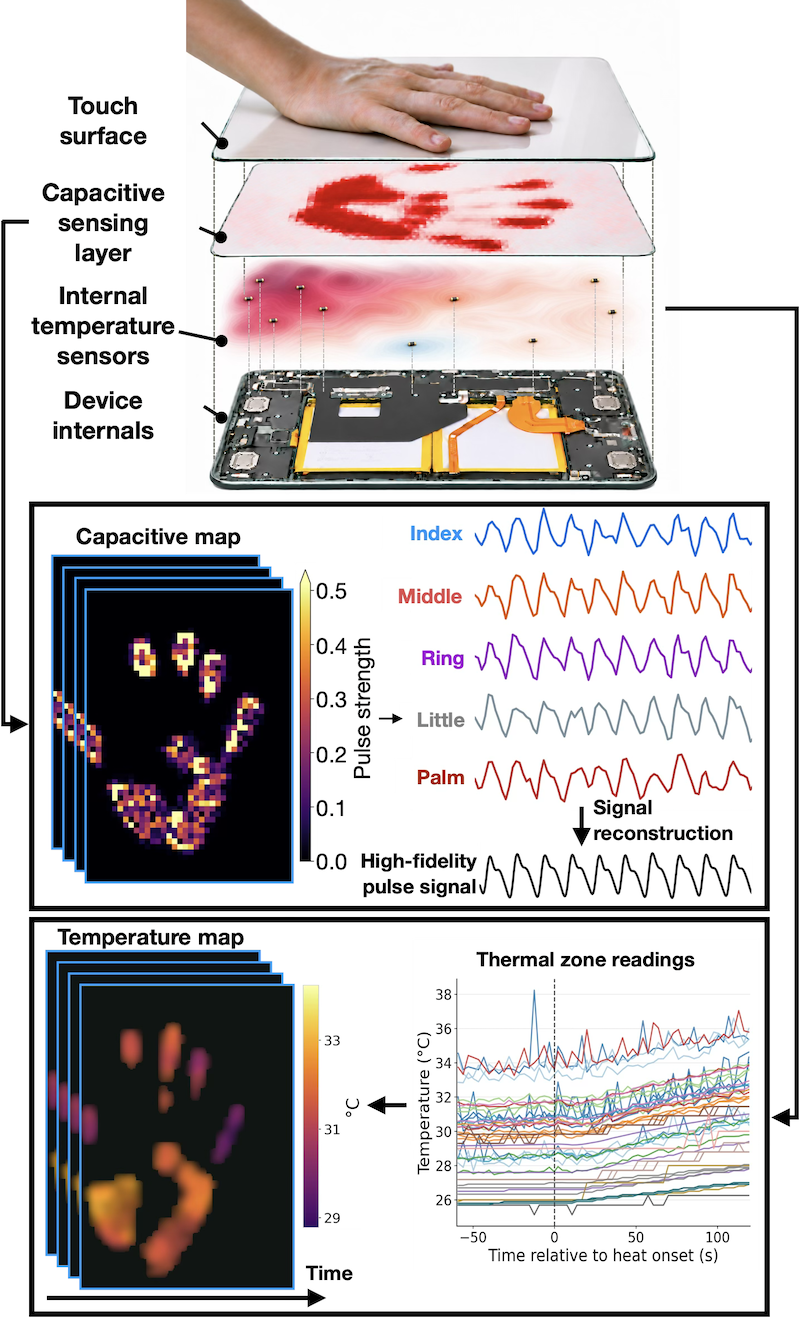}
  \caption{Overview of our capacitive and thermal sensing approach to reconstructing a spatiotemporal map of blood flow using the tablet's touchscreen and internal thermal sensors. Position of internal thermal sensors is for illustrative purposes only.}%
  \label{fig:fig1}
  \Description{Placeholder description for the ThermoVein teaser figure.}
\end{figure}

\vspace{-12pt}\section{Introduction}
Here we ask: \textit{``Can commodity touchscreens be transformed into cameras that measure blood flow across the hand?''} Spatial monitoring of hand blood flow addresses an important clinical need for individuals with peripheral circulation problems (e.g. Raynaud's disease), digital ischemia, and traumatic vascular injury~\cite{lima2002perfusion,hernandez2019andromeda,dinsdale2023raynaud}. These conditions are often spatially localized, with blood flow reduced in individual fingers while neighboring fingers remain unaffected~\cite{NIAMS2017-ja,allen2021pad}. However, current assessment often relies on visual inspection of skin color~\cite{ESVM2017}, which is subjective and difficult on darker skin~\cite{MedlinePlusRaynaud}. Objective \textit{spatial} measurement of hand perfusion can enable timely intervention and reduce the risk of complications~\cite{BSR_SSc_2024}.

Prior work has focused on vision-based techniques for photoplethysmography imaging~\cite{rubins2023photoplethysmography,kamshilin2015essence, kamshilin2011ippg, kumar2020pulsecam, poh2010noncontact}, but these techniques typically require specialized setups with optical filters and dedicated illumination at specific wavelengths and are sensitive to changes in ambient lighting conditions. Within the mobile and wireless systems community, previous work~\cite{zhang2026lubdubdecoder, ha2020contactless, liang2025acoustoscillogram, wang2020csi, lee2018novel, cao2026phonotonos, zhu2026measuring} has predominantly focused on acoustic or radio-frequency approaches that only provide measurements at a single anatomical site~\cite{zhang2026lubdubdecoder, ha2020contactless, liang2025acoustoscillogram, wang2020csi, lee2018novel, cao2026phonotonos} or a few discrete sites~\cite{zhu2026measuring}, rather than continuous images of blood flow.

Here, we present {\sysname}, a system that uniquely transforms the touchscreen of commodity tablets and smartphones into a ``camera'' that maps blood flow across the hand, revealing hemodynamic patterns that are invisible to the human eye, without the need for additional sensors. 

We focus on two complementary indicators of blood flow: {\bf (1)} the \textit{perfusion map}, which captures spatial variations in blood flow across the hand~\cite{lima2002perfusion,sun2024perfusionindex}; and {\bf (2)} the \textit{thermal map}, which measures how much blood reaches the skin~\cite{rubinstein1990gradient} and is used clinically to assess impaired hand circulation ~\cite{kurumatani1986usefulness, bogadi1994diagnostic, schwarze1992fingeroscillometry}. We realize this vision by repurposing two classes of sensor arrays already embedded in commodity devices:

\squishenum
\item \textbf{Blood flow imaging using capacitive touch sensors.}
As blood flows in and out of the hand, it changes the dielectric properties of the tissue and the hand's mechanical coupling with the screen. Our key observation is that the touchscreen's \textit{dense array of capacitive sensors}, conventionally used to detect touches, is sensitive enough to pick up these changes, capturing blood flow across the hand.

However, the raw capacitance image primarily reflects contact between the hand and screen. Recovering cardiac activity at each pixel is challenging because noise and variations in contact pressure and mechanical coupling obscure the subtle pulsatile signals. To address this challenge, we correlate each pixel's capacitance changes with an optical pulse reference recorded by the device’s front camera, which then allows us to construct a spatial map of pulse strength across the hand. We then reconstruct high-fidelity pulse waveforms at selected locations to recover fine-grained features such as the waveform foot and dicrotic notch.

\item \textbf{Skin temperature imaging using internal thermal sensors.} When a hand is placed on the screen, it transfers heat to the tablet. Our key observation is that the tablets \textit{internal temperature sensors} used to monitor their electronic components, also respond to surface heat from the hand.

The challenge is that heat from the hand must diffuse through the display stack before reaching the thermal sensors, whose locations are undocumented, making it unclear how their readings correspond to different regions of the hand.

To address this challenge, we identify the factors that govern how heat propagates through the display, and systematically characterize them to build a  \textit{thermal transfer function} that analytically relates surface temperature to internal sensor readings by characterizing heat attenuation and delay through the display, hand contact area, and the device’s pre-contact temperature, which reflects ambient conditions and heat generated by running apps. A one-time calibration identifies the thermal zone that best tracks each region of the screen. We combine this spatial mapping with the thermal transfer function to reconstruct a regional temperature map of the hand.

\squishenumend

Together, these two sensing subsystems provide complementary views of blood flow from a single hand placement that could be used to evaluate changes in skin circulation.

\subsubsection{Key results}
\noindent Below we summarize our key results:
\squishlist
\item {\bf Capacitive perfusion imaging.} In an IRB-approved study across 22 participants, our system identifies a finger with reduced blood flow with 97\% accuracy, and captured physiologically expected changes in blood flow in response to cuff-based arterial occlusion and temperature perturbation. The system also estimated heart rate and inter-beat interval across the fingers and palm with a mean absolute error (MAE) of 0.73~bpm and 21.8ms respectively, and reconstructed high-resolution pulse morphology with a correlation of $r=0.902$ to a reference PPG sensor.
\item {\bf Skin temperature imaging.} Across 22 participants, our system reconstructs regional temperature maps across eight anatomical regions with an area-weighted MAE of 0.85\,$^\circ$C. The whole-hand model is calibrated solely on benchtop data, without fitting to users. In a preliminary test with one participant, the same model also estimated temperature at the foot and sacrum with MAEs of 0.45 and 0.73\,$^\circ$C.
\item {\bf Generalization and robustness.} We demonstrate that our system {\bf (1)} generalizes to new users without per-user calibration, {\bf (2)} works on smartphones, {\bf (3)} generalizes across different contact pressure and hand sizes, and {\bf (4)} generalizes to different environment and operation conditions.

\noindent {\bf Participant selection and ethical considerations.} Raynaud's phenomenon occur unpredictably during episodic attacks related to coldness or emotional stress~\cite{haque2020raynaud}, making them challenging to capture in a scheduled study~\cite{dinsdale2023ambulatory}. We did not provoke Raynaud's attacks given expert and ethical concerns about causing pain or prolonged ischemia~\cite{maverakis2014consensus}. Instead, our study (Sec.~\ref{sec:eval-cpg-image}) evaluates controlled perturbations in healthy participants with well-established physiological effects on blood flow~\cite{yu2024elasticbandages,rezazadehshirazi2021reactivehyperemia,bender2020thermal,rendell1998hyperemia}: finger compression using a rubber band, arm compression with a blood pressure cuff, hand warming and cooling.

\squishend

\subsubsection{Broader outlook.} To our knowledge, {\sysname} is the first system to transform commodity touchscreens into a blood flow imaging tool, resolving spatial maps of cardiac and thermal activity across the hand without additional sensors. Because tablets and smartphones are already widely owned, this approach could bring vascular assessment to underserved and remote communities, and support at-home monitoring, such as during telemedicine consultations for individuals with limited mobility. All required calibration is performed once, and can be carried out by the device manufacturer or app developer before deployment.

\section{Capacitive cardiac imaging using touchscreens}

\begin{figure}[t]
\centering
\includegraphics[width=\linewidth]{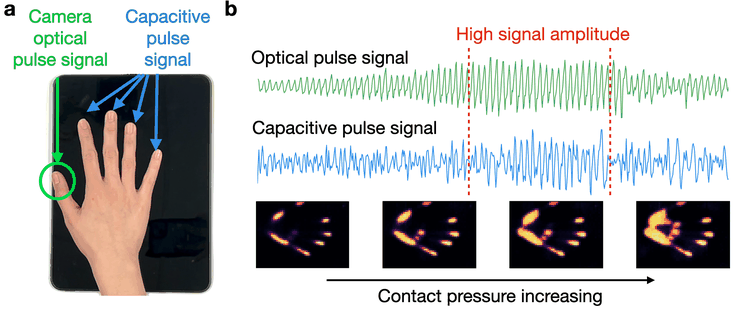}
\vspace{-1em}
\caption{{\bf (a)} Data collection setup. {\bf (b)} Effect of contact pressure on signal quality.}
\label{fig:cap1}
\end{figure}

\subsection{Challenges in capacitive pulse sensing}
Our goal is to use the capacitive screen to produce a time-varying map of blood flow. Fig.~\ref{fig:cap1}a shows our setup. The fingers and palm rest on the touchscreen which records a raw capacitance map of the hand, while the thumb covers the front camera to record an optical pulse reference. Ideally, when we plot the capacitance values of a given pixel over time, we would be able to get a time trace of pulsatile blood flow activity with periodic beats that reveal the strength of blood flow. 

\begin{figure}[t]
\centering
\includegraphics[width=\linewidth]{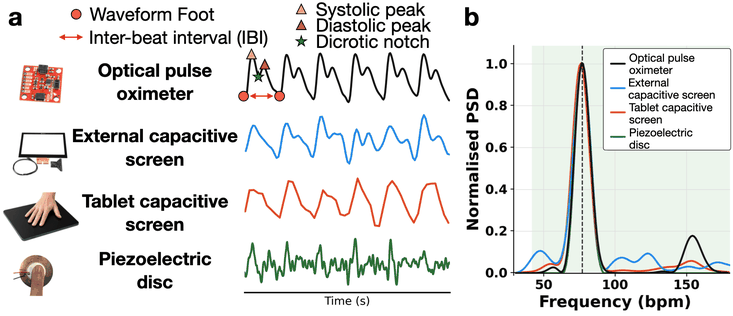}
\vspace{-2em}
\caption{Comparison of pulse signals from different sensors in the {\bf (a)} time and {\bf (b)} frequency domain.}
\label{fig:signals}
\end{figure}

However, in practice, the capacitive pulse signal appears noisy and does not exhibit clear waveform landmarks (Fig.~\ref{fig:signals}a). There are two reasons for this:

\subsubsection{Sensitivity to contact pressure.} Prior studies~\cite{may2021effects,sirkia2024investigating} have shown that contact pressure substantially affects the amplitude of pulse signals. We perform an experiment demonstrating this by recording two signals as the users gradually increases contact pressure (Fig.~\ref{fig:cap1}a):
\squishlist
\item \textit{Front-camera optical pulse signal.} Recorded with the thumb covering the tablet's front camera at 15~Hz.
\item \textit{Tablet capacitive pulse signal.} Recorded using a OnePlus Pad (OPD2203) touchscreen at approximately 7~Hz and resampled to 10~Hz\footnote{The OnePlus Pad’s touch controller stops streaming capacitance values after 120~s without detected motion. To maintain continuous streaming, we use the OnePlus Stylo~2 active stylus~\cite{oneplus_stylo2}, which periodically exchanges electrical signals with the touchscreen even when both the stylus and hand remain stationary. The stylus tip need not touch the display and it can rest against the tablet’s side.}.
\squishend

Fig.~\ref{fig:cap1}b shows that the amplitudes of both capacitive and optical pulse signals follow a similar nonlinear relationship with contact pressure: they initially increase, reach a maximum, and then decrease, consistent with prior oscillometric and photoplethysmographic studies~\cite{drzewiecki1994theory,chandrasekhar2019formulas,forouzanfar2015oscillometric,may2021phantom,sirkia2024contactpressure,xuan2023bpclip}.

We leverage this relationship to guide users toward the pressure that maximizes pulse amplitude. At the start of a measurement, the user performs a short sweep from light to firm pressure while the optical pulse signal provides a reference that identifies the pressure resulting in maximum pulse amplitude. During measurement, an on-screen guide provides real-time feedback—\emph{press harder}, \emph{ease off}, or \emph{hold}—to maintain this pressure. 

\subsubsection{Sensitivity to noise and mechanical coupling.} 
\label{sec:challenge2}
The capacitive screen responds to changes in \textit{electrical and mechanical coupling} and can be modeled using the parallel-plate capacitor approximation\footnote{
$C_{\mathrm{meas}}(t) = \varepsilon_0 \varepsilon_r(t) A(t)/d(t) + n(t)$ where $\varepsilon_0$ is the vacuum permittivity,
$\varepsilon_r(t)$ the tissue permittivity, $A(t)$ the contact area, and $d(t)$ the effective skin-electrode separation, and $n(t)$ the measurement noise.}~\cite{UnknownUnknown-eo}. Small variations in finger--screen contact may therefore obscure the weak cardiac component. To investigate this, we compare signals from three additional sensing configurations (Fig.~\ref{fig:signals}):
\squishlist
\item \textit{Optical pulse oximeter signal.} Recorded using MAX30101 pulse oximeter sensor~\cite{ppg_ref}, sampled at 50~Hz.
\item \textit{External touchscreen capacitive signal.} Recorded using an ATEVK-MXT2952TD-A maXTouch Evaluation Kit at 25~Hz.
\item \textit{Piezoelectric signal.} Recorded using a piezoelectric disc to measure dynamic mechanical changes at 2000~Hz.
\squishend

We then plot their time traces and and power spectral densities in Fig.~\ref{fig:signals}, which reveals several observations:
\squishlist
\item The optical pulse signal exhibits clear periodic cardiac cycles with identifiable waveform landmarks including the waveform \textit{foot} which enables computing \textit{inter-beat interval (IBI)}, the \textit{systolic and diastolic peak}, and the \textit{dicrotic notch}.
\item In contrast, both capacitive signals are irregular, even for the external screen sampled at 25~Hz. This indicates that low sampling rate alone does not explain the irregularity of the capacitive pulse signal.
\item The piezoelectric signal also exhibits irregular waveforms without clearly identifiable cardiac landmarks, suggesting that mechanical pulse sensing is inherently less regular than optical sensing.
\item Despite differences in waveform shape, all sensors exhibit a clear dominant frequency at the heart rate (Fig.~\ref{fig:signals}b).
\squishend

\begin{figure}[t]
\centering
\includegraphics[width=\linewidth]{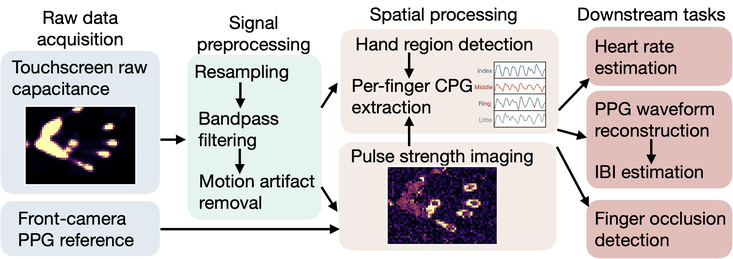}
\caption{{\bf \sysname{} capacitive cardiac imaging pipeline.} Our system turns the touchscreen's raw capacitance frames into a pulse strength map across the whole screen and extracts a high-fidelity pulse waveform from every finger. 
}
\label{fig:pipeline-cpg}
\Description{System pipeline diagram showing the CPG and temperature estimation pipelines side by side.}
\end{figure}

Together, these observations indicate that cardiac activity remains detectable in the capacitive signal despite waveform variability. %

\subsection{Capacitive pulse imaging and waveform reconstruction}
\label{sec:cpg-pipeline}
The goal here is to generate a map of pulse strength along the hand to visualize circulation. We note that the raw capacitance map returned by the touchscreen (Fig.~\ref{fig:cap1}) is not an indication of pulse strength but rather reflects capacitive coupling between the hand and screen. 

\subsubsection{Computing the capacitive pulse strength map} 
To compute pulse strength at each pixel, we first resample each pixel's capacitance signal to 10~Hz. We then remove motion artifacts by discarding samples where the signal's amplitude envelope exceeds the recording's median envelope by more than three median absolute deviations. Finally, we bandpass filter each remaining segment to 0.7--4.0~Hz.

\begin{figure}[t]
\centering
\includegraphics[width=0.85\linewidth]{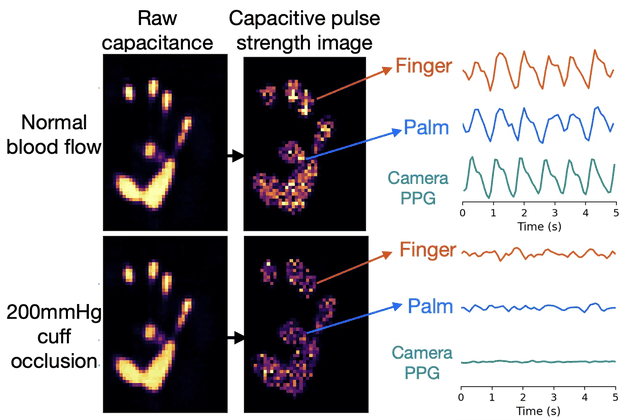}
\caption{Imaging and extracting capacitive pulse signal across the hand. During 200~mmHg cuff occlusion, the raw capacitance map barely changes, while the pulse strength image and both finger and palm waveforms attenuate. } %
\label{fig:cpg-imaging}
\end{figure}

We estimate pulse strength by measuring how much of each pixel’s capacitance variation follows the optical pulse recorded by the front camera: \(S = 2\sqrt{2}\,|r|\,\sigma\), where \(\sigma\) is the standard deviation of its capacitance signal and \(r\) is the Pearson correlation with the front-camera optical pulse. The product \(|r|\sigma\) gives the RMS amplitude of the capacitive component aligned with the optical reference. Assuming this component is approximately sinusoidal, the factor \(2\sqrt{2}\) converts its RMS amplitude to a peak-to-peak value~\cite{psu_simple_linear_regression,ni_signal_analyzers}. This yields the capacitive pulse strength map in Fig.~\ref{fig:cpg-imaging}. We note that this pulse strength map can be computed without the front-camera reference with a modest reduction of 0.1~bpm in heart rate estimation (Appendix Sec.~\ref{sec:bench-nopPG}).

\subsubsection{Extracting regional pulse signals and heart rate}
We focus on extracting the capacitive signal at each of the four fingers and the palm which we locate using blob detection algorithms. A blob is labeled palm when it covers at least 30 pixels or spans at least 9 pixels in either direction, while fingertips are within $8\times8$-pixel patches. For each region, we select the six pixels with the largest $S$ and average them into one capacitive pulse waveform.

We estimate heart rate over 20\,s epochs with a 10\,s hop. Within each epoch, we compute the Welch power spectral density (PSD) of the signal in the cardiac band of 0.7--3.0\,Hz (42--180\,bpm). The heart rate is taken as the spectral peak, refined by parabolic interpolation across the three surrounding frequency bins.

\subsubsection{Reconstructing high-fidelity pulse waveform}
While the raw capacitive pulse signals at each location is sufficient for pulse strength imaging and estimating heart rate, each individual pulse remain irregular due to variations in mechanical coupling (Sec.~\ref{sec:challenge2}). To recover fine-grained pulse landmarks such as the waveform foot and dicrotic notch, we train a signal reconstruction model on paired capacitive pulse signals and optical PPG recorded from the other hand. The optical reference is required only for training. At inference, the model reconstructs the waveform from the capacitive signal alone. 

The model is a dilated residual 1-D convolutional network consisting of five residual blocks (dilations 1, 2, 4, 8, 16, kernel size 5) , giving a receptive field that spans multiple cardiac cycles. We train the network with negative Pearson correlation on the waveform ($1 - r$) and on its first temporal derivative ($1 - r_{\Delta}$) with equal weight, plus an MSE regularizer (weight 0.2). The derivative term penalizes misalignment of waveform peaks and troughs, whose positions correspond to zero-crossings of the first derivative. %

We compute interbeat intervals (IBIs) from the reconstructed waveform as the time between consecutive waveform feet. Feet are detected with a minimum prominence of 0.3 standard deviations and a minimum separation of 0.65 times the cardiac period estimated from the waveform’s dominant spectral frequency.
\section{Thermal imaging using internal temperature sensors}
\label{sec:therm-char}

\begin{figure}[t]
\centering
\includegraphics[width=\linewidth]{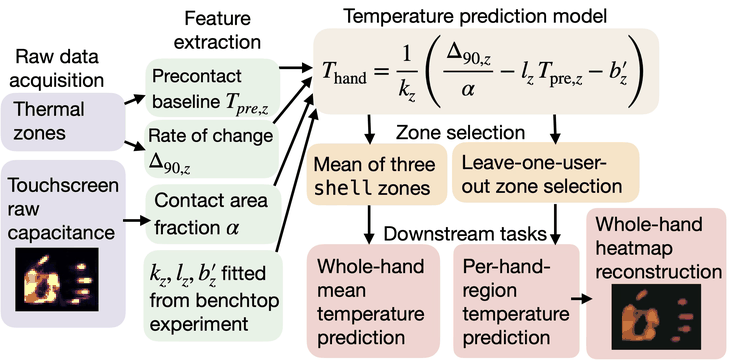}
\caption{{\bf \sysname{} temperature estimation pipeline.} Our system takes the tablet's internal thermal zone readings and reconstructs a temperature heatmap of the hand. 
}
\label{fig:pipeline-therm}
\Description{System pipeline diagram showing the CPG and temperature estimation pipelines side by side.}
\end{figure}

We develop our thermal imaging method in three steps. First, we characterize the tablet’s thermal response to surface heating through benchtop experiments (Sec.~\ref{sec:therm_function}). Second, we extend these measurements to the human hand, accounting for differences in contact area (Sec.~\ref{sec:therm_image}). Finally, we combine these findings into a thermal transfer function that predicts temperatures across eight hand regions (Sec.~\ref{sec:function}).

\subsection{Benchtop characterization}
\label{sec:therm_function}

\begin{figure*}[htbp]
\centering
\includegraphics[width=\linewidth]{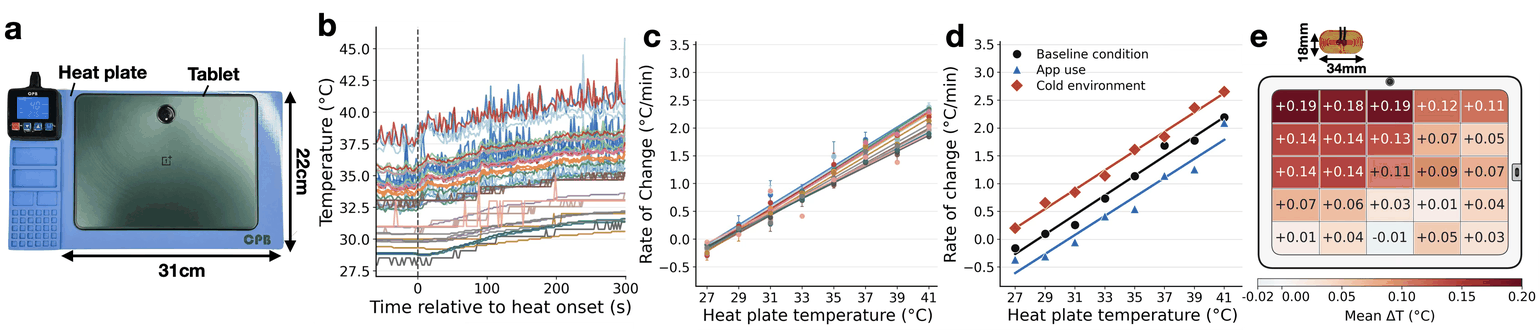}
\caption{Thermal response to uniform and localized surface heating. (a)~Setup for uniform whole-screen heating using a heat plate.
(b)~Thermal zone temperatures over time following heat application.
(c)~Relationship between heat plate temperature and rate of temperature change across thermal zones~under the baseline temperature condition. 
(b,c) Each color represents one group of thermal zones.
(d)~Effect of pre-contact temperature on tablet's thermal response.
(e)~Spatial sensitivity to localized heating. (d,e) shows the rate of change as the mean response over the \texttt{Shell} thermal zones.}

\label{fig:thermal-wholepad}
\end{figure*}

\subsubsection{Internal thermal response to surface heating}
\label{sec:therm-char}
To understand the relationship between surface temperature on the tablet screen and the internal thermal sensor readings, we place the tablet screen on a heat plate that heats up the whole screen uniformly, perform a temperature sweep from 26 to $41\,^\circ$C in steps of $2\,^\circ$C (note that human hand temperature typically lies between about 28 and $34\,^\circ$C) and measure the thermal readings (Fig.~\ref{fig:thermal-wholepad}a). 

At each temperature setpoint we let the tablet stabilize for 2 minutes, place it over the plate, and poll the tablet's internal thermal sensors for 5 minutes until every zone reaches a temperature plateau. For this experiment, we keep the screen at minimum brightness, and run a black full-screen app to minimize device heating due to onboard processes. We separately assess the thermal effects of onboard processes. Measurements were performed in a $24\,^\circ$C room.

To access the tablet's temperature measurements, we root the device and sample its built-in \texttt{sysfs} thermal interface at 0.4~Hz. The OnePlus Pad exposes 54 thermal zones, of which 51 report usable temperatures and three return fixed sentinel values. These zones are software abstractions rather than necessarily distinct physical thermistors~\cite{linux_thermal_zones,linux_thermal_framework,android_thermal_hal}. Because their mapping to the underlying sensors is undocumented, we characterize their responses empirically.

\squishlist
\item When setting the heat plate to $35\,^\circ$C, all thermal zones warm up, confirming that heat applied at the outer glass propagates through the display stack and reaches the internal thermal zones (Fig.~\ref{fig:thermal-wholepad}b).

\item The rate of temperature change across all thermal zones linearly correlates with the surface plate temperature, with coefficient $R^2 = 0.981$ (range $0.897$ to $0.997$) (Fig.~\ref{fig:thermal-wholepad}c). We measure this rate of change as the temperature increase $\Delta_{90,z}$ in thermal zone $z$ over the first 90 seconds after surface contact. This is the shortest observation window beyond which our sensitivity analysis shows diminishing improvements in surface temperature estimation accuracy (Appendix Sec.~\ref{sec:sensitivity_window_length}, Fig.~\ref{fig:thermal-window}). 
We model this relationship separately for each thermal zone as:
{\setlength{\abovedisplayskip}{4pt}
\setlength{\belowdisplayskip}{4pt}
\setlength{\abovedisplayshortskip}{4pt}
\setlength{\belowdisplayshortskip}{4pt}
\begin{equation}
\Delta_{90,z} = k_z\, T_{\mathrm{plate}} + b_z
\label{eq:therm-plate}
\end{equation}}
where $k_z$ and $b_z$ are the slope and intercept fitted for thermal zone $z$.

\item Of the 51 usable zones, we select the three \texttt{Shell} zones (\texttt{shell\_front}, \texttt{shell\_frame}, \texttt{shell\_back}) as the best candidates for surface temperature estimation. They exhibit the highest correlation with plate temperature ($R^2 \geq 0.997$) and the lowest baseline variability ($\sigma \approx 0.02,^\circ$C, Appendix Fig.~\ref{fig:thermal-noise}). Fitting Eq.~\ref{eq:therm-plate} to the average of the three \texttt{Shell} zones gives $k_{Shell} = 0.264\,^\circ\text{C/min}$ per $^\circ$C and $b_{Shell} = -7.527\,^\circ\text{C/min}$.
\squishend

For completeness, we characterize {\bf (1)} the thermal transfer effects in the inverse direction by heating up the tablet internally by stress testing the CPU and GPU and measuring the surface temperature with thermistors in Appendix Sec.~\ref{sec:thermal-barrier} and {\bf (2)} the baseline fluctuation for all the thermal zones in Appendix Sec.~\ref{sec:thermal-noise}.

\subsubsection{Accounting for the tablet's baseline temperature}
The tablet’s \emph{pre-contact baseline temperature} $T_{\mathrm{pre},z}$ which is the thermal zone reading before any object contacts the surface, has thus far been controlled. To determine if modifying this variable will have an effect on thermal estimates of surface temperature, we repeat the whole-screen temperature sweep under two additional conditions that perturb this baseline temperature: a colder environment at approximately $21\,^\circ$C, and simulated app use that stresses the processors. We find that the mean pre-contact baseline temperature is $24.1\,^\circ$C when the room temperature is $21\,^\circ$C, $27.4\,^\circ$C when the room temperature is $24\,^\circ$C, and $31.2\,^\circ$C during simulated app use.

{Fig.~\ref{fig:thermal-wholepad}d shows the mean \texttt{shell}-zone response under these three conditions. The fitted curves have similar slopes, differing by less than 3\%, but are vertically offset. The colder tablet warms faster while the warmer tablet under simulated app use warms more slowly. To account for these effects, we extend our thermal transfer function Eq.~\ref{eq:therm-plate}  to model the effects of the pre-contact baseline temperature:
{\setlength{\abovedisplayskip}{4pt}
\setlength{\belowdisplayskip}{4pt}
\setlength{\abovedisplayshortskip}{4pt}
\setlength{\belowdisplayshortskip}{4pt}
\begin{equation}
\Delta_{90,z} = k_z\,T_{\mathrm{plate}} + l_z\,T_{\mathrm{pre},z} + b'_z,
\label{eq:therm-plate-base}
\end{equation}
where $l_z$ captures the effect of the tablet's initial temperature and $b'_z$ is the revised intercept. A joint fit across the three conditions gives $l_{Shell}=-0.170 ^\circ\text{C/min}$ per $^\circ$C and $b'_{Shell}=-2.513\,^\circ\text{C/min}$ 
for the mean of \texttt{Shell} zones.  Under leave-one-condition-out evaluation across the three conditions, including $T_{\mathrm{pre},z}$ reduces the plate-temperature estimation MAE from $2.53$ to $0.83\,^\circ$C.

\subsubsection{Identifying the most thermally responsive region for hand placement} While the previous experiment heated the entire screen uniformly, a hand contacts only a limited region. Because the internal thermistors are not necessarily distributed uniformly beneath the display, we next identify the screen region most sensitive to surface heating to guide hand placement.

To do this, we characterize the spatial sensitivity of the screen by dividing it into a $5\times5$ grid and heating one cell at a time using a \(34\times18\)~mm flexible polyimide film heater maintained at \(35\,^\circ\)C~\cite{meccanixity_heater_film}. Fig.~\ref{fig:thermal-wholepad}e shows the mean of the three \texttt{Shell} zone's temperature change $180$\,s after heat is applied. The response exhibits a clear gradient from the top left to the bottom right. Specifically, the upper-left quadrant is the most responsive, producing a mean temperature rise of \(0.15\,^\circ\)C, which is around three times of the remaining cells \(0.05\,^\circ\)C. We note that this pattern is consistent with the location of the main heat-generating components, the CPU and GPU, which lies beneath the upper-left portion of the screen, as observed through thermal imaging during device stress testing (Appendix Fig.~\ref{fig:thermal-barrier}). Based on this analysis, in our human subject study, participants place their hand on the upper-left quadrant of the tablet (Sec.~\ref{sec:eval}).

\subsection{From benchtop measurements to hand temperature estimation.} 
\label{sec:therm_image}

\begin{figure*}[htbp]
    \centering
    \includegraphics[width=\linewidth]{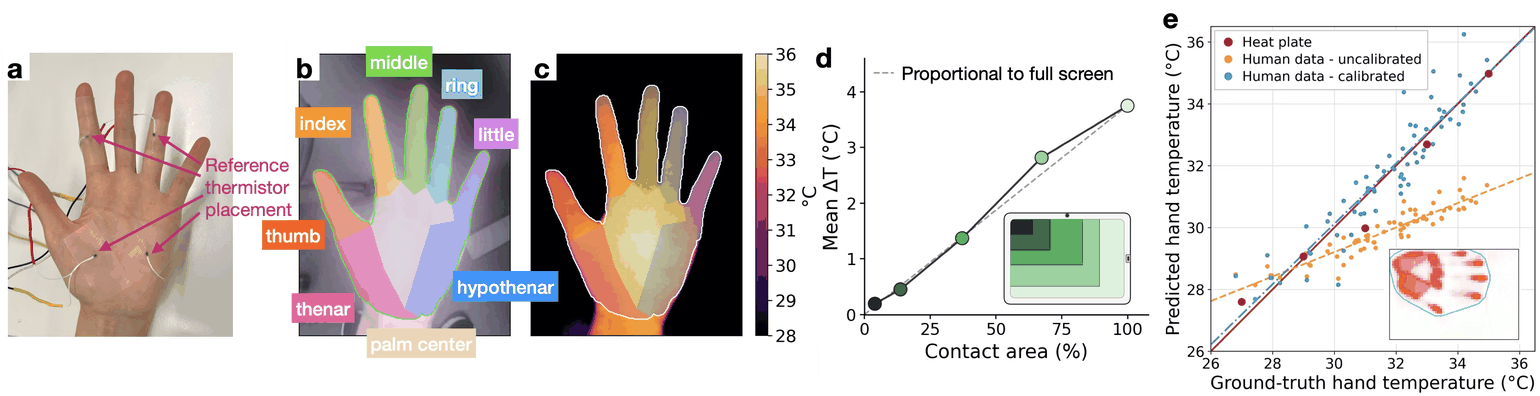}
    \caption{{\bf Regional hand temperature prediction.} {\bf (a)} Data collection setup. {\bf (b)} The eight anatomical regions annotated on the visible-light and {\bf (c)} thermal camera reference images. (d) Effect of contact area size. Y-axis is the the mean temperature change of the three \texttt{Shell} zones. (e) Compensating for the hand's contact area size enables accurate thermal estimates using a model trained on benchtop heat plate data.
    }
    \label{fig:hand-regions}
\end{figure*}

Our experiments have so far focused on fixed-size heat plates. Translating these measurements to the human hand requires accounting for differences in human hand sizes, which vary across individuals. Based on Fourier’s law of heat conduction\footnote{$\dot{Q} = -kA\,\mathrm{d}T/\mathrm{d}x$, where $\dot{Q}$ is the heat transfer rate, $k$ is the thermal conductivity, $A$ is the contact area, and $\mathrm{d}T/\mathrm{d}x$ is the temperature gradient along the heat-flow direction~\cite{nptel_conduction}}, we expect a smaller contact area to produce a proportionally smaller thermal response.

To evaluate how differences in hand contact area affect temperature estimation, we perform an IRB-approved human subjects study across 22 subjects (demographic details in Sec.~\ref{sec:eval}), where we obtain a ground truth thermal reading of the human hand as detailed below.

\subsubsection{Ground-truth temperature measurement.} \label{sec:thermal_gt} We obtain a ground truth thermal image of the hand, using a thermal camera (FLIR C5~\cite{flir}) and a series of four NTC contact thermistors (TTS-10KC3-BZ~\cite{thermistors}) in two steps. 

\noindent {\bf Step 1: Thermal calibration.} The thermal camera captures temperature readings across the entire hand but has a manufacturer-specified accuracy of \({\pm}3^\circ\)C. To calibrate these readings, we attach the four NTC contact thermistors to the participant's hand using medical tape and sample them at 2~Hz (Fig.~\ref{fig:hand-regions}a). We use the thermistor readings as reference points to compute an affine temperature correction for the thermal image.

\noindent {\bf Step 2: Temperature extraction.} We segment the hand into eight anatomical regions using MediaPipe~\cite{mediapipe_hands} (Fig.~\ref{fig:hand-regions}b,c). We define the ground-truth temperature of each region as the mean calibrated temperature of all pixels within that region. We define the ground-truth measurement of the whole hand as the mean reading of the four contact thermistors at the palm immediately before the hand touches the tablet.

\vspace{-10pt}

\subsubsection{Accounting for size of hand contact area on thermal response}

To demonstrate the importance of accounting for hand size, we first predict surface temperature directly from the benchtop model trained on the heatpad in Eq.~\ref{eq:therm-plate}, which fits the heat plate data closely (\(R^2 = 0.98\); Sec.~\ref{sec:therm-char}, Fig.~\ref{fig:thermal-wholepad}c). However, applying this model directly to the 22-participant cohort yields an MAE of \(2.17\,^\circ\)C (orange line in Fig.~\ref{fig:hand-regions}e). This is because the hand covers only about 41\% of the display on average (range 34--52\% across the full human dataset).

To compensate for this difference in contact area, we first test in a benchtop experiment whether the thermal response scales linearly with contact area. We fix the heat plate temperature at \(35\,^\circ\)C and vary its contact area from 4\% to 100\% of the display (Fig.~\ref{fig:hand-regions}d). 

As the mean temperature rise increases approximately linearly with contact area, we scale the whole-screen response in Eq.~\ref{eq:therm-plate-base} by $\alpha$, the fraction of the screen the hand covers:
{\setlength{\abovedisplayskip}{4pt}
\setlength{\belowdisplayskip}{4pt}
\setlength{\abovedisplayshortskip}{4pt}
\setlength{\belowdisplayshortskip}{4pt}
\begin{equation}
\Delta_{90,z} = \alpha\,(k_z\,T_{\mathrm{hand}} + l_z\,T_{\mathrm{pre},z} + b'_z)
\label{eq:therm-hand}
\end{equation}

\noindent Applying this contact-area scaling to each human measurement reduces the MAE from \(2.17\) to $0.63\,^\circ$C.

\subsection{Putting it all together into a thermal transfer function}
\label{sec:function}
Our goal now is to predict the temperature of the hand from the thermal zone readings. We do this using the thermal transfer function Eq.~\ref{eq:therm-hand}, by solving for $T_{\mathrm{hand}}$:
{\setlength{\abovedisplayskip}{4pt}
\setlength{\belowdisplayskip}{4pt}
\setlength{\abovedisplayshortskip}{4pt}
\setlength{\belowdisplayshortskip}{4pt}
\begin{equation}
T_{\mathrm{hand}} = \frac{1}{k_z}\left(\frac{\Delta_{90,z}}{\alpha} - l_z\,T_{\mathrm{pre},z} - b'_z\right)
\label{eq:therm-model}
\end{equation}

\noindent {\bf Whole-hand temperature prediction.} For whole-hand prediction, we use the average of three \texttt{Shell} zones ( \texttt{shell\_front}, \texttt{shell\_frame}, and \texttt{shell\_back}). We measure its baseline temperature before contact and its 90-second response after contact, then apply Eq.~\ref{eq:therm-model} to estimate $T_{\mathrm{hand}}$.

\noindent \textit{We note that this temperature estimation model is calibrated solely using benchtop data and does not need fitting to the user population. This is consequential because it means that generalization to new devices does not require running a new user study, and only requires a one-time calibration by the manufacturer or app developer.}

\noindent {\bf Hand region temperature prediction.} For each of the eight hand regions, we find the thermal zone that best predicts surface temperature by sweeping across all zones and selecting the one that minimizes MAE during leave-one-user-out cross-validation across participants in the user study. We find that the most predictive thermal zone differs for each hand region. \texttt{shell\_front} best predicts thenar and palm center, the mean of three \texttt{shell} zones best predicts hypothenar region, and \texttt{quiet\_ntc} best predicts all five fingers.

\section{Evaluation}

\begin{figure*}[tbp]
    \centering
    \includegraphics[width=\linewidth]{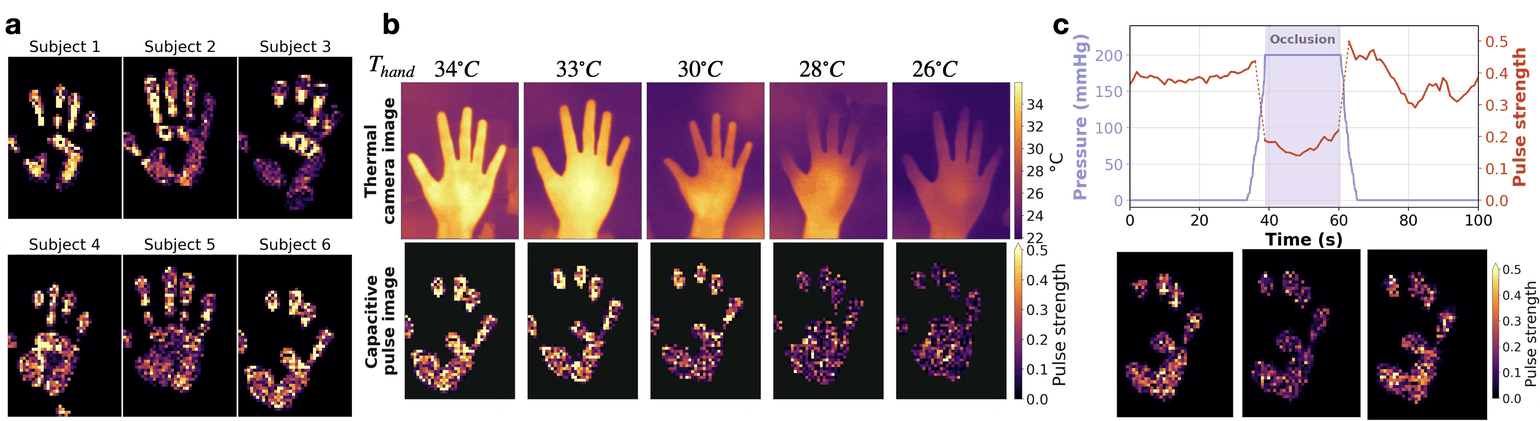}
    \caption{Capacitive blood flow imaging. {\bf (a)} Capacitive image across different subjects. Reconstructed images for all participants available in the Appendix. {\bf (b)} Changes in capacitive blood-flow images in response to hand temperature changes measured with a thermal camera. (c) Capacitive blood flow image changes in response to blood pressure cuff occlusion at 200~mmHg.}
    \label{fig:cpg-image}
\end{figure*}

\label{sec:eval}
This study was approved by our Institutional Review Board (STUDY2026\_00000220) and complied with relevant ethical regulations. We recruited 22 healthy adults (Fig.~\ref{fig:demographics}) with 12 female, 10~male, mean age $25 \pm 3$~years, mean height $171 \pm 8$~cm, mean weight $64 \pm 12$~kg. Per-participant mean resting heart rates, measured by the dedicated optical pulse oximeter, ranged from $63$ to $90$~bpm, mean $74 \pm 7$~bpm.

\subsection{Capacitive cardiac sensing and imaging}

\begin{figure}[tbp]
    \centering
    \includegraphics[width=\linewidth]{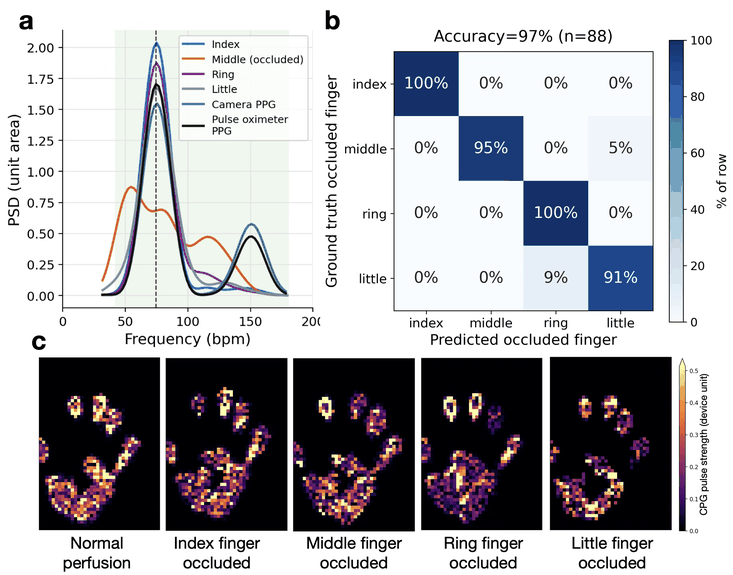}
    \caption{Detecting reduced blood flow in a single finger. \textbf{(a)}~Example PSD when middle finger is occluded. 
    \textbf{(b)}~Confusion matrix for classifying occluded finger. 
    (c) Capacitive blood flow image when different fingers are occluded. } %
    \label{fig:cpg-image}
\end{figure}

Here we show the results of our capacitive imaging method (Sec.~\ref{sec:cpg-pipeline}) across subjects. Obtaining a ground truth image of blood flow using camera-based PPG imaging~\cite{rubins2023photoplethysmography,kamshilin2015essence, kamshilin2011ippg, kumar2020pulsecam, poh2010noncontact} is challenging as the palm needs to be placed on the tablet screen to be measured using our system. Lifting the hand would change the contact pressure and thus the blood-flow pattern being measured. 

We validate the capacitive images by observing how it varies across subjects, and by looking at how it changes based on physiological perturbations that are known to affect blood flow: reduced blood flow when the hand is cooled, and reduced blood flow during arterial occlusion.

\subsubsection{Blood flow imaging across subjects}
\label{sec:eval-cpg-image}
We acquired capacitive pulse signal across the whole hand, including the palm and fingers, on 10 subjects. Fig.~\ref{fig:cpg-image}a shows the capacitive blood flow image for six example subjects, showing visibly different blood flow distributions across the hand. 

\subsubsection{Effect of temperature perturbations on blood flow}
Fig.~\ref{fig:cpg-image}b shows how the capacitive blood flow image changes for different temperatures as captured using a thermal camera. The figure shows the same user's hand at approximately 34, 33, 30, 28, and 26\,$^\circ$C. At the warmer temperatures, the capacitive images contain bright, high-pulse-strength regions across the fingers and palm. As the hand cools, these regions progressively dim, showing particularly pronounced attenuation at 28 and 26\,$^\circ$C. This is consistent with the medical literature which finds that peripheral vasoconstriction reduces both skin temperature and pulsatile blood volume~\cite{rubinstein1990gradient, bogadi1994diagnostic, budidha2018ear}. 

\subsubsection{Effect of reduced blood flow at the hand}
We then test the capacitive image's response to a reduction in whole-hand blood flow by inflating an upper-arm cuff to 200~mmHg then releasing it. Fig.~\ref{fig:cpg-image}c plots whole-hand mean pulse strength alongside cuff pressure, showing that during occlusion, the whole-hand's pulse strength decreases, which recovers after cuff release.

\subsubsection{Detecting reduced blood flow in a single finger}
\label{sec:rubber-band}

\begin{figure*}[t]
    \centering
    \includegraphics[width=\linewidth]{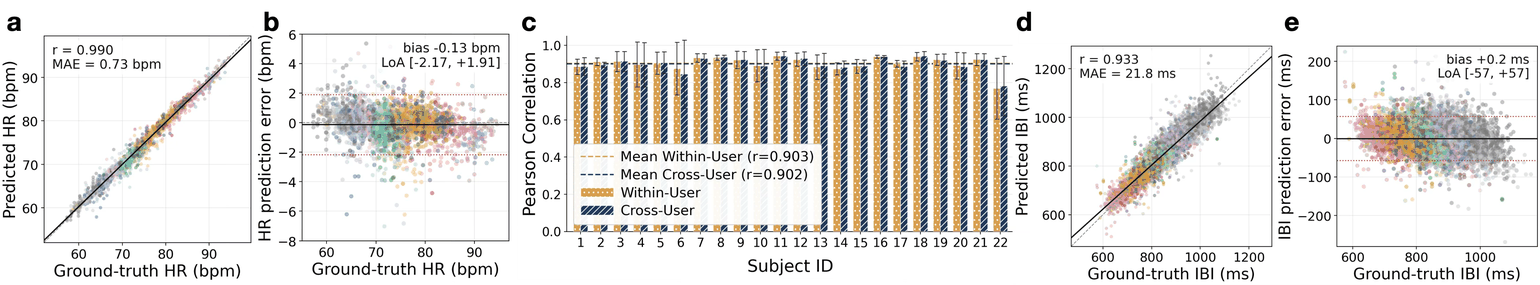}
    \caption{Heart-rate (HR) estimation, pulse-waveform reconstruction and inter-beat interval (IBI) estimation. (a) Estimated vs. ground-truth HR. (b) Bland--Altman plot of HR prediction error. (c) Per-subject Pearson correlation between reconstructed capacitive cardiac signal and pulse oximeter PPG.  (d) Cross-user estimated vs.\ ground-truth IBI (e) Bland--Altman plot of IBI prediction error. }
    \label{fig:hr-main}
\end{figure*}

In conditions such as Raynaud’s phenomenon and peripheral arterial disease, blood flow can be severely reduced in individual fingers while neighboring fingers remain unaffected~\cite{NIAMS2017-ja,allen2021pad,dinsdale2023raynaud}. We evaluate whether {\sysname} can identify which finger has reduced blood flow from the capacitive pulse strength map (Fig.~\ref{fig:cpg-image}c).

We emulate reduced flow at a single finger by wrapping an elastic rubber band around a finger until the participant reports firm pressure. Each participant completes four one-minute recordings (one per occluded finger), yielding 88 sessions across 22 participants. 
Fig.~\ref{fig:cpg-image}a shows an example PSD when the middle finger is occluded. The well-perfused fingers produce narrow peaks at the heart rate, while the occluded finger's spectrum is attenuated and broadened. 

We classify the occluded finger with a training-free, \emph{unsupervised} score computed over 20\,s windows. The score quantifies how strongly the capacitive signal aligns with the reference camera PPG signal, combining the heart-rate frequency power, peak alignment with front-camera PPG, cross-pixel phase coherence, and pulse amplitude. Across 88 recordings, the classifier achieves 97\% accuracy (Fig.~\ref{fig:cpg-image}b), identifying the index and ring fingers perfectly and the middle and little fingers with 95\% and 91\% accuracy, respectively.

\subsubsection{Heart rate estimation}

We evaluate heart-rate estimation accuracy across 22 subjects (all 22 subjects have finger data, 10 of which have palm data) using our heart rate estimation pipeline (Sec.~\ref{sec:cpg-pipeline}) against the pulse oximeter PPG as ground truth. We record two 4-minute sessions of static hand contact. The thumb covers the front camera and the optical PPG is used as a reference.

Fig.~\ref{fig:hr-main}a shows that over a total of 3070 20\,s epochs, the predicted heart rate achieves a Pearson correlation of $r = 0.990$ and a mean absolute error (MAE) of 0.73\,bpm. The Bland--Altman plot (Fig.~\ref{fig:hr-main}b) shows a near-zero bias of $-0.13$\,bpm with 95\% limits of agreement (LoA) of $[-2.17, +1.91]$\,bpm.

Per-finger accuracy is consistent across all four fingers and the palm. The index ($r=0.991$, MAE $0.68$\,bpm), middle ($r=0.992$, MAE $0.65$\,bpm), ring ($r=0.992$, MAE $0.69$\,bpm), little finger ($r=0.987$, MAE $0.73$\,bpm) all achieve correlations above $0.980$ and sub-$1$\,bpm MAE. The palm achieves comparably accurate estimation at $r=0.970$ and MAE of $1.18$\,bpm, although its modestly higher error may reflect thicker palmar tissue and deeper vasculature, which can attenuate pulse signals and reduce SNR~\cite{fine2021sources}. These errors fall within the ${\pm}5$~bpm accuracy requirement for heart rate meters in ANSI/AAMI EC13~\cite{aami2002ec13}.

\subsubsection{Reconstructing waveform morphology and landmark timing}
\label{sec:eval_reconstruction}

We evaluate our signal reconstruction algorithm (Sec.~\ref{sec:cpg-pipeline}), which reconstructs a higher-fidelity optical pulse waveform from the capacitive signal, and evaluate the accuracy of the reconstructed inter-beat intervals (IBIs). We consider two evaluation schemes: \emph{within-user}, where each subject's data are split into train and test folds, and \emph{cross-user}, where the model is trained and tested in a leave-one-user-out scheme. Here, recordings are segmented into 10\,s epochs. 

Fig.~\ref{fig:hr-main}c reports the per-subject Pearson correlation between the reconstructed and pulse oximeter PPG waveform. The within-user scheme achieves a mean correlation of $0.903 \pm 0.037$ and the cross-user scheme $0.902 \pm 0.037$. The comparable performance shows that our system generalizes across individuals without per-user calibration. 

Fig.~\ref{fig:hr-main}d--e reports the cross-user results for IBI estimation results derived from the reconstructed PPG waveform. %
Across all subjects, the predicted IBI achieves a Pearson correlation of $r = 0.933$ with an MAE of 21.8\,ms. Bland--Altman analysis shows a near-zero bias of $+0.2$\,ms and 95\% limits of agreement of $[-57, +57]$\,ms, demonstrating that the reconstructed waveform preserves beat-to-beat timing. Across hand regions, palm waveform correlation is lower than across the fingers ($0.866 \pm 0.093$ versus $0.910 \pm 0.055$) and IBI error slightly higher than the fingers ($23.0$ versus $22.3$\,ms), consistent with the observation in heart-rate estimation and potentially due to the palm’s thicker tissue and deeper vasculature.

\subsection{Thermal imaging}
We evaluate our thermal imaging system. Before a measurement with the hand, we close all running processes on the tablet and wait for the tablet's temperature to reach a thermal equilibrium, which we define as changing no more than $0.2\,^\circ$C/min. Each participant completed measurements at three hand temperatures: at room temperature, after warming the hand with a hand warmer at $40\,^\circ$C, and after cooling it with a cold pack (${\sim}20\,^\circ$C), each applied for 20~min. Because the hand gradually returns toward its resting temperature after warming or cooling, and thermoregulatory responses vary between individuals, the collected data span a range of hand temperatures from 27--35\,$^\circ$C.

\subsubsection{Hand temperature heatmap reconstruction}

\begin{figure}[tbp]
    \centering
    \includegraphics[width=\linewidth]{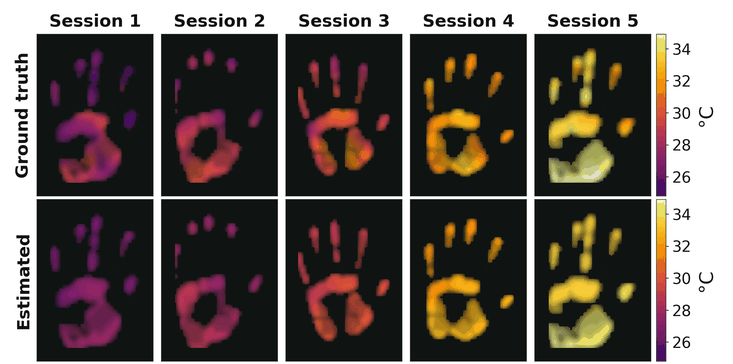}
    \vspace{-1em}
    \caption{ Reconstructed thermal images of the hand across the temperature range from our study. Thermal images from all participants are in the Appendix. 
    }
    \label{fig:thermal-map}
\end{figure}

We reconstruct a thermal image of the hand by assigning temperature values to each region and rendering a 2D heatmap using regional estimates from our algorithm. Fig.~\ref{fig:thermal-map} shows five examples spanning the range of hand temperatures in our dataset, ordered from cooler to warmer, with mean temperatures of $27.3$, $28.5$, $29.8$, $32.2$, and $33.8\,^\circ$C, respectively. Across the five examples, the palm-to-finger temperature gradient ranges from approximately $0.5$ to $2.0\,^\circ$C.

Across all 66 measurement sessions, we computed the imaging error between our estimated and ground truth thermal image and achieved an area-weighted MAE of $0.85\,^\circ$. We compute this by spatially weighting each region's MAE by the number of pixels the region occupies, so larger regions contribute proportionally to the overall error.

\subsubsection{Whole-hand temperature estimation}
Here we evaluate whole-hand mean temperature estimation. Our results in Fig.~\ref{fig:hand-regions1} show that across the observed range of 27--35\,$^\circ$C, our temperature estimates achieve an MAE of $0.56\,^\circ$C with a correlation $R^2 = 0.85$. The MAE is below the ${>}1\,^\circ$C fingertip-to-dorsum temperature difference used in clinical thermography to flag abnormal hand blood flow in Raynaud’s~\cite{anderson2007distal}. Bland--Altman analysis shows a bias of $-0.08\,^\circ$C and 95\% limits of agreement of $[-1.52, +1.37]\,^\circ$C. %

\subsubsection{Regional hand temperature estimation}
We next evaluate temperature estimation for each of the eight hand regions, with ground truth obtained as described in Sec.~\ref{sec:thermal_gt}. Across all eight regions (Fig.~\ref{fig:hand-regions} and Appendix Fig.~\ref{fig:hand-regions2}), MAE ranges from $0.66$ to $1.14^\circ$C and $R^2$ from $0.70$ to $0.81$. The hypothenar region achieves the lowest MAE of $0.66\,^\circ$C ($R^2 = 0.81$). The five finger regions show moderately higher errors, from $0.95\,^\circ$C for the ring finger ($R^2 = 0.81$) to $1.14\,^\circ$C for the little finger ($R^2 = 0.76$).  While all regions achieve low errors, the palm regions likely perform better than the fingers because its larger contact area transfers more heat to the screen, producing a stronger and more stable thermal response.

\subsubsection{Heatmap reconstruction at other body sites.}
\label{sec:body-therm}

\begin{figure}[tbp]
    \centering
    \includegraphics[width=\linewidth]{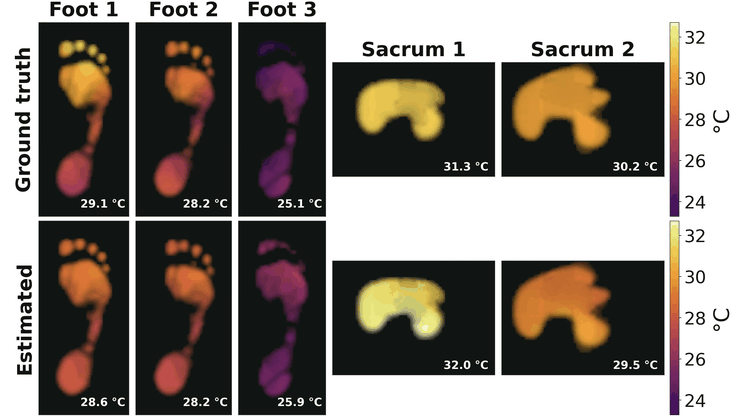}
    \vspace{-1em}
    \caption{Heatmap reconstruction at the foot and sacrum.}
    \label{fig:body-therm}
\end{figure}

\begin{figure*}[thbp]
    \centering
    \includegraphics[width=\linewidth]{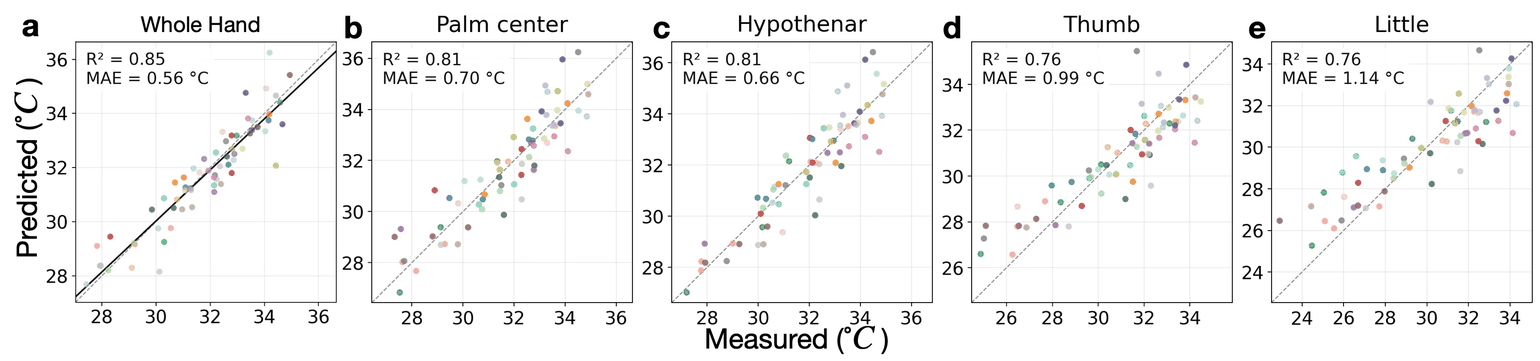}
    \caption{Correlation plots of ground truth and estimated temperature for (a) whole-hand mean temperature estimation, and (b--e) regional hand temperature estimation for four of the eight palmar regions, including best (palm center) and worst (little finger) performing regions based on MAE. Plots for remaining regions are comparable and in the Appendix Fig.~\ref{fig:hand-regions2} }
    \label{fig:hand-regions1}
\end{figure*}

Beyond the hands, skin temperature is used to monitor ulcer risk at the feet of people with diabetes~\cite{lavery2004home,armstrong2007skin} and at the sacrum of bed-bound patients~\cite{baron2023thermography}, but camera-based thermography requires repositioning the patient to view the skin~\cite{jiang2022infrared}. Here we explore the feasibility of thermal imaging using the tablet at these sites.

We collected the data of one participant placing the sole of the foot (4 sessions) and the sacrum (2 sessions) on the tablet, with four thermistors taped within the contact area and thermal camera provided ground truth. Foot and sacral temperatures varied naturally from session to session. Since this dataset was too small to train site-specific models, we applied the hand-trained model directly. The model reconstructs the heatmap by mapping where the eight hand regions typically sit on the tablet onto the corresponding parts of the foot or sacrum.

Fig.~\ref{fig:body-therm} shows the reference and estimated heatmaps with the mean contact temperature shown in the lower-right corner of each panel. Across sessions, the mean-temperature MAE was 0.45\,$^\circ$C for the foot and 0.73\,$^\circ$C for the sacrum, comparable to the whole-hand MAE of 0.58\,$^\circ$C. Whether this approach generalizes to other body sites requires further validation with a larger and more diverse dataset.

\subsection{Benchmarks}
\label{sec:bench}

\begin{figure}[t]
    \centering
    \includegraphics[width=\linewidth]{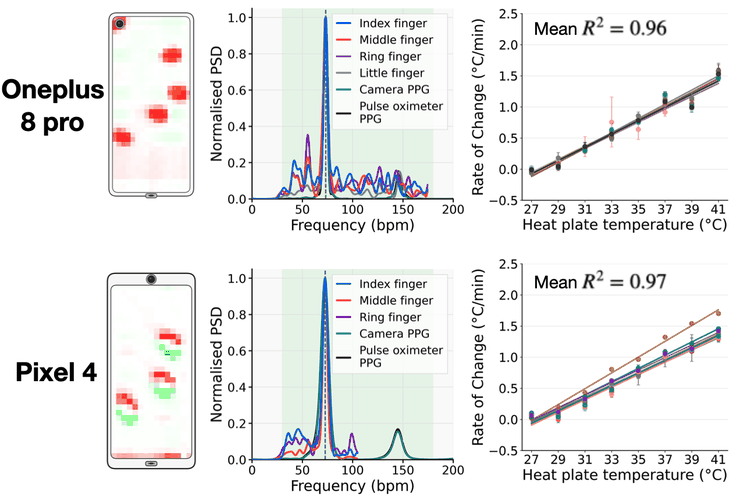}
    \caption{Cross-device generalization on two smartphones for CPG and thermal estimates. }
    \label{fig:bm}
\end{figure}

\begin{figure}[t]
    \centering
    \includegraphics[width=0.7\linewidth]{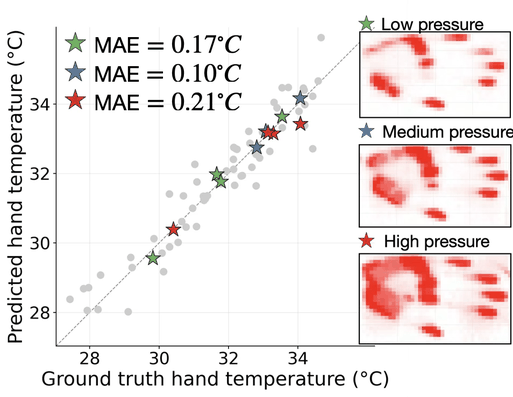}
    \caption{Effect of contact pressure on surface temperature estimates. Circles are predictions from the 22-subject main evaluation. Stars are additional measurements from one participant at low, medium, and high contact pressure.} %
    \label{fig:bm}
\end{figure}

\subsubsection{Cross-device generalization}
\label{sec:bench-devices}

We evaluate cross-device generalization on two rooted smartphones (Table~\ref{tab:devices}).

\begin{table}[h]
\centering
\setlength{\abovecaptionskip}{2pt}   %
\setlength{\belowcaptionskip}{2pt}   %
\caption{{\bf Device sensing specifications.} Table~\ref{tab:zone-list} lists all thermal zones on each device.}
\label{tab:devices}
\fontsize{7}{8}\selectfont
\setlength{\tabcolsep}{3pt}
\renewcommand{\arraystretch}{0.9}    %
\setlength{\aboverulesep}{0.2ex}     %
\setlength{\belowrulesep}{0.2ex}     %
\resizebox{\columnwidth}{!}{%
\begin{tabular}{@{}lccc@{}}
\toprule
\textbf{Device} & \textbf{Cap.\ map} & \textbf{Cap.\ rate} & \textbf{Thermal zones} \\
\midrule
OnePlus Pad (tablet)   & \(38\times54\) & 7.3\,Hz & 51 \\
OnePlus 8 Pro (phone)  & \(17\times38\) & 5.9\,Hz & 41 \\
Google Pixel 4 (phone) & \(15\times32\) & 3.6\,Hz & 48 \\
\bottomrule
\end{tabular}
}
\vspace{-6pt}                         %
\end{table}

\noindent {\bf Capacitive plethysmography.}
Fig.~\ref{fig:bm}a shows that for both tested devices the dominant frequency of the capacitive pulse signals are aligned with the frequency obtained from the front-camera optical pulse signal. We note that due to the size of the Pixel 4 screen, only three fingers can be on the screen in a single measurement. Although its display controller represents each contact point as a bipolar pattern with positive and negative values, the pulse waveform remains detectable.

\noindent {\bf Surface temperature estimates.}
We measure the relation between the internal thermal sensors' rate of temperature increase, which is dominant factor in our thermal response function. To do this, we repeat the controlled heating protocol using the heat plate (Sec~\ref{sec:therm_function}). Fig.~\ref{fig:bm}a shows the relationship between the surface temperature and the rate of temperature change for each thermal zone group. Each colored line represents a group of thermal zones, and the error bars show the standard deviation across the zones within each group. The  mean correlation coefficient $r$ across groups is $0.959$ for the OnePlus~8~Pro, and $0.973$ for the Pixel~4.

\subsubsection{Effect of contact pressure on surface thermal estimates.} 
\label{sec:bench-pressure}
One participant performed 10 sessions at qualitatively low (4 sessions), medium (3 sessions), and high (3 sessions) pressure levels. We apply the thermal transfer function (Eq.~\ref{eq:therm-model}) to predict these 10 sessions. Fig.~\ref{fig:bm}b shows that temperature estimates remain accurate across all three levels, with MAEs of $0.17$, $0.10$, and $0.27\,^\circ$C respectively. This suggests that our model, which accounts for the increased heat transfer caused by a larger contact area at higher pressures, produces thermal estimates that are robust to variations in hand pressure.

These results show that a single hand placement supports simultaneous capacitive pulse sensing and temperature estimation. Since pulse signal quality depends on contact pressure (Fig.~\ref{fig:cap1}), our system guides users toward the pressure that maximizes pulse quality, while temperature estimates remain robust to these pressure variations.

\subsubsection{Power consumption}

\begin{table}[t]
\centering
\caption{{\bf Per-component power consumption on OnePlus Pad.} Values in parentheses show the increase over idle.}
\vspace{-1em}
\label{tab:power}
\fontsize{7}{8}\selectfont
\setlength{\tabcolsep}{4pt}
\begin{tabular}{@{}lrr@{}}
\toprule
\textbf{Condition} & \textbf{Current (mA)} & \textbf{Battery life} \\
\midrule
Idle, screen on      & 430         & 20.5\,h \\
\midrule
\quad + Touch polling   & 528 (+98)   & 16.7\,h \\
\quad + Front camera    & 594 (+164)  & 14.8\,h \\
\quad + Thermal polling & 548 (+118)  & 16.1\,h \\
\quad + Stylus keep-alive & 491 (+61) & 17.9\,h \\
\midrule
All combined         & 856 (+426)  & 10.3\,h \\
\bottomrule
\end{tabular}
\end{table}

{\sysname} requires several concurrently active processes during a measurement, including polling the capacitance screen, streaming the front-camera for an optical PPG reference, polling the thermal zones, and keeping the touch controller active through the stylus. We measured the current draw of each component on the OnePlus Pad (8{,}801\,mAh battery) by reading the kernel's instantaneous current reporting node (\texttt{current\_now}) at 1\,Hz for 60\,s per condition with ADB routed over Wi-Fi. 

Table~\ref{tab:power} shows the incremental power consumption of each component, as well as their combined effects. The individual power consumptions sum to 439\,mA, matching the combined measurement of 441\,mA within measurement noise. On a full charge the tablet can sustain continuous sensing for approximately 10.3 hours. Each measurement takes 90~s, bounded by the thermal measurement time, so a full charge supports 410 measurements. 

\subsubsection{User experience survey}
We evaluated how the user experience of our system through a post-study survey containing questions on a five-point Likert scale  ($1$ = Not at all, $5$ = Very much) (see Sec.~\ref{sec:user-study}, Fig.~\ref{fig:survey}). Participants rated the system as comfortable (mean $4.5 \pm 0.6$), easy to use for capacitive pulse sensing (mean $4.4 \pm 0.9$), and easy to use for temperature measurement (mean $4.7 \pm 0.4$).  The modestly lower ease-of-use score for capacitive pulse sensing is likely due to the need to maintain an optimal hand contact pressure during CPG measurement, which the temperature measurement does not require. 

\section{Related work}
\label{sec:rw}

{\bf Cardiovascular sensing.} Spatial imaging of blood flow conventionally uses expensive sensor setups limited to clinical settings including laser Doppler flowmetry, laser speckle contrast imaging ~\cite{cracowski2016laser,roustit2010lsci}, and infrared thermography~\cite{wilkinson2018coldchallenge}. 

Optical photoplethysmography (PPG) approaches have been proposed to capture a spatially resolved map of pulse signals but require dedicated illumination sources such as arrays of LEDs~\cite{kamshilin2011ippg,jin2022photoplethysmographic} or high-speed cameras~\cite{cao2023remote}. 

Prior works have also focused on acoustic~\cite{ liu2024acousaf, liang2025acoustoscillogram, zhang2026lubdubdecoder}, radio-frequency~\cite{singh2023remote, zhu2026measuring,wang2020csi,lee2018novel}, and inertial measurement unit based approaches~\cite{fu2026unlocking}, but these approaches do not focus on cardiac imaging, and are typically focused on extracting the pulse waveform at isolated anatomical sites.

In contrast, we are to the best of our knowledge the first to perform cardiac imaging through capacitive and thermal sensing using a commodity smart devices without the need for additional specialized hardware.

\noindent {\bf Capacitive sensing on mobile devices.} Capacitive sensors have been used to measure the pulse waveforms at the fingertip and temple~\cite{Srinivasa2015-hw,yang2023iontronic,hyman1964capacitance}. However, prior work has used custom or external capacitive sensors to measure a single contact site~\cite{nguyen2025underscreen,kimbahune2021heart,kim2020capacitive}. The closest related work~\cite{biometrics2022touchscreens} demonstrated pulse-waveform sensing from a single finger using a smartphone touchscreen for authentication. In contrast, we use the touchscreen’s spatial capacitive array to enable imaging of blood flow through {\bf (1)} an estimated pulse strength map {\bf (2)} a super-resolution pipeline to extract key waveform landmarks, and {\bf (3)} further use the capacitive image to guide the reconstruction of the thermal map.

\noindent {\bf Thermal sensing on mobile devices.} Prior work on temperature sensing in mobile and wearable devices broadly falls into two categories. The first integrates dedicated temperature-sensing hardware specifically for physiological monitoring including the Pixel 8~\cite{McHugh-Johnson2024-rk}, Apple Watch~\cite{UnknownUnknown-nt}, Oura Ring~\cite{de-Zambotti2024-ut,Unknown2019-qc}, Samsung Galaxy Ring~\cite{Unknown2025-tj}, and ThermalEarring~\cite{xue2024thermal}. A second approach repurposes thermal sensors already embedded in commodity devices for thermal management. FeverPhone~\cite{breda2023feverphone} and TherMobile~\cite{jun2022thermobile}, for example, use internal smartphone thermal sensors to produce a scalar estimate body temperature.

\begin{table}[t]
\centering
\caption{\textbf{Comparison of prior work on cardiac sensing.}}
\label{tab:related_work}
\vspace{-1em}
\resizebox{\columnwidth}{!}{%
\begin{tabular}{llcccc}
\toprule
\textbf{Reference} &
\textbf{\makecell[l]{Sensing\\modality}} &
\textbf{\makecell{Unmodified\\commodity device}} &
\textbf{\makecell{Pulse\\waveform}} &
\textbf{\makecell{Temperature\\sensing}} &
\textbf{\makecell{Spatial\\imaging}} \\
\midrule

Smartphone PPG~\cite{wang2016hemaapp,wang2018seismo}
& Optical & \cmark & \cmark & \xmark & \xmark \\

Remote PPG~\cite{wang2016algorithmic,liu2023rppg}
& Optical & \xmark & \cmark & \xmark & \cmark \\

Acoustic~\cite{liu2024acousaf,liang2025acoustoscillogram,zhang2026lubdubdecoder}
& Acoustic & \cmark & \cmark & \xmark & \xmark \\

RF~\cite{singh2023remote,zhu2026measuring,wang2020csi,lee2018novel}
& RF & \xmark & \cmark & \xmark & \xmark \\

IMU~\cite{fu2026unlocking}
& Inertial & \cmark & \cmark & \xmark & \xmark \\

Capacitive~\cite{biometrics2022touchscreens}
& Capacitive & \cmark & \cmark & \xmark & \xmark \\

FeverPhone~\cite{breda2023feverphone}
& Thermal & \cmark & \xmark & \cmark & \xmark \\

\midrule
\rowcolor{gray!20}
\textbf{\sysname}
& \textbf{\makecell[l]{Capacitive\\+ thermal}} & \cmark & \cmark & \cmark & \cmark \\

\bottomrule
\end{tabular}%
}
\vspace{-0.5em}
\end{table}

Our work similarly repurposes internal thermal sensors, but importantly is focused on imaging, and develops algorithms to enable reconstruction of a thermal map of the hand, validated against external thermistors and a thermal camera.

\section{Discussion}

\noindent {\bf Pulse detection at other body sites.} Pressure injuries most often develop over bony prominences such as the sacrum and heels, where impaired skin blood flow is linked to tissue damage~\cite{li2020pressureinjury,bergstrand2014sacral}. While our results show that our system can produce thermal estimates of the foot and sacrum (Sec.~\ref{sec:body-therm}), it is challenging to obtain reliable pulsatile signals at the foot, sacrum, heels or elbows. This is likely because the skin of the sole is thick and the other sites have little soft tissue over bone. Flexible capacitive arrays embedded in mattresses, cushions, or clothing could further enable measurements at these locations. We leave the evaluation of these approaches to future work.

\noindent {\bf Higher-resolution images.} Obtaining higher-resolution perfusion maps could be achieved through a future setup with a standalone transparent touchscreen, where the hand is placed on the screen, while a camera mounted beneath it. This setup would collect paired capacitive readings for the screen while simultaneously recording the remote photoplethysmography signal~\cite{rubins2023photoplethysmography,kamshilin2015essence, kamshilin2011ippg, kumar2020pulsecam, poh2010noncontact} from the camera beneath it. A machine learning model could be used to find the mapping between the two and enable reconstruction of higher-resolution perfusion maps.

\pagebreak

\appendix
\section{Appendix}
\setcounter{figure}{0}
\setcounter{table}{0}
\renewcommand{\thefigure}{A\arabic{figure}}
\renewcommand{\thetable}{A\arabic{table}}

\subsection{Additional characterization of capacitance plethysmography}

\subsubsection{Capacitive pulse strength map estimation without front-camera optical reference}
\label{sec:bench-nopPG}

\begin{figure}[h]
\centering
\includegraphics[width=0.6\linewidth]{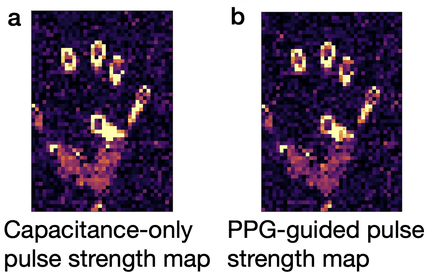}
\caption{{\bf Capacitive pulse strength map with and without front-camera optical pulse signal guidance.} The pulse strength map retains the same spatial pattern even without the front-camera guidance.}
\label{fig:cpg-only-map}
\end{figure}

Our main pipeline constructs a capacitive pulse strength map by correlating against the front-camera optical pulse signal to select the best pixels around each finger and the palm. For each of these anatomical regions, we consider an $8\times8$-pixel patch centered on each fingertip's centroid, and the patch corresponding to the palm is a region with at least 30 pixels or spans at least 9 pixels in either direction.

Here we show that constructing the pulse strength map can be done without the front-camera optical reference. To do this, we score each pixel using two rules: (1) \emph{Pulse coherence} which measures how much a pixel's peak frequency correlates with the patch's "shared" frequency, taken as the amplitude-weighted first principal component of the patch; and (2) \emph{Contact strength} the signal amplitude of the pixel divided by the strongest pixel in the patch. 

In addition, for pixel selection, when multiple hand regions touch the screen simultaneously they share a common heart rate, so we can use peak frequencies across all contacting regions to cross-supervise each selection.

Using this approach, we can reconstruct the pulse strength map even without the front-camera as a guide (Fig.~\ref{fig:cpg-only-map}). For heart rate prediction, we achieve an MAE of 0.77~bpm without using the front-camera as a reference. This is within 0.1~bpm of the PPG-guided selector at 0.68~bpm. A real-time front-camera PPG reference is therefore not strictly required, although it does improve accuracy when available.

\subsection{Additional characterization of thermal imaging system}

\subsubsection{Heat transfer through the display stack.}
\label{sec:thermal-barrier}

\begin{figure}[htbp]
    \centering
    \includegraphics[width=\linewidth]{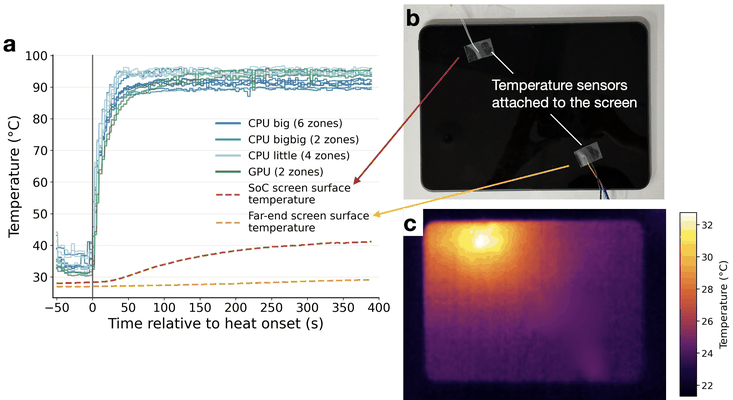}
    \caption{{\bf Heat transfer through the display stack.}
    (a)~Internal and external thermal sensor readings. Internal sensors show a rapid, large temperature rise, while external sensors show a delayed, attenuated response.
    (b) The two external temperature sensors on the screen.
    (c)~A thermal-camera view of the tablet showing the CPU and GPU as the warmest regions. 
     }
    \label{fig:thermal-barrier}
\end{figure}

In the main text, we quantified the attenuation and delay introduced by the display stack (Sec.~\ref{sec:therm-char}), by placing a heat source (the heatpad and hand) on the screen and measure the internal thermal sensor responses. 

Here, we perform the inverse experiment (Fig.~\ref{fig:thermal-barrier}), where the heat source is from inside the device, where we run every processor core at full load, and measure the thermal response on the screen using thermistors and a thermal camera. We also keep track of the internal thermal sensor readings.

\squishlist
\item The thermal-camera image (Fig.~\ref{fig:thermal-barrier}b) confirms that the warmth concentrates directly over the processor while the rest of the glass stays cool. 
\item The internal thermistors at the CPU and GPU zones jumped to $90$--$100\,^\circ$C within $50$\,s. 
\item The surface thermistors close to the CPU and GPU zones rose only from about $30\,^\circ$C to $41\,^\circ$C and did so gradually over roughly $400$\,s, while the thermistor far from the CPU/GPU barely increased. 
\squishend

\subsubsection{Sensitivity to measurement window length}
\label{sec:sensitivity_window_length}
\begin{figure}[htbp]
    \centering
    \includegraphics[width=0.6\linewidth]{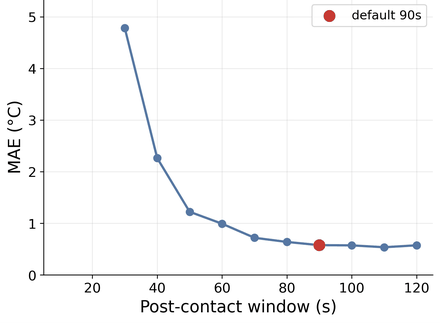}
    \caption{{\bf Sensitivity to measurement window length.} }
    \label{fig:thermal-window}
\end{figure}

The most important parameter of the hand-temperature estimator  (Eq.~\ref{eq:therm-model}) uses the rate of temperature change from the start to 90 seconds after hand contact with the screen. 

We show in Fig.~\ref{fig:thermal-window}, that using a shorter window for this measurement increases the error of temperature estimates. In particular using only 30~s produces an MAE of $4.8\,^\circ$C. Due to the delay of heat transfer through the display stack, the internal thermal sensors have barely begun to respond to the hand. The error reaches a minimum of $0.58\,^\circ$C at 90s window length beyond which increasing window length gives diminishing improvements.

\subsubsection{Thermal sensor variability}
\label{sec:thermal-noise}

\begin{figure}[htbp]
    \centering
    \includegraphics[width=\linewidth]{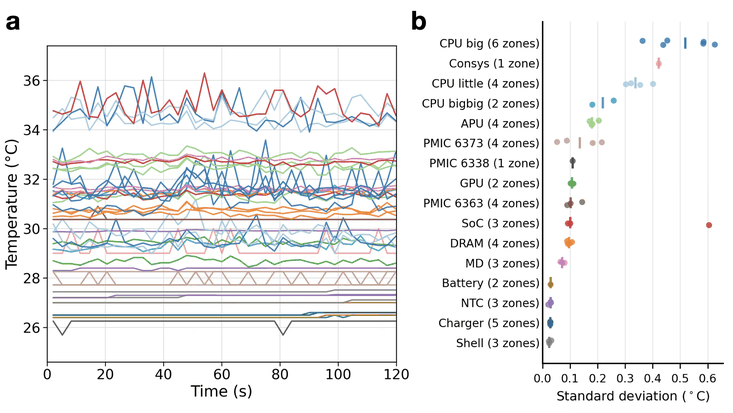}
    \caption{{\bf Thermal zone baseline fluctuations.} (a) Thermal zone reading over time. (b) Standard deviation of thermal zone variation.}
    \label{fig:thermal-noise}
\end{figure}

We characterize the sensor variability of the internal thermal sensors. To do this, we recorded the tablet for 5 minutes with the screen on and all applications closed. 

Fig.~\ref{fig:thermal-noise} shows that different thermal zone families exhibit different amounts of fluctuation. The CPU families fluctuate the most, with a median of $0.52\,^\circ$C for the big cores and individual zones reaching $0.63\,^\circ$C. The \texttt{soc\_max} zone shows brief spikes of more than $3\,^\circ$C from background activity. The Consys and PMIC zones also appear noisy because they report in coarse steps. In contrast, the shell, battery, charger, and NTC zones vary by only $0.02$--$0.03\,^\circ$C, about $20\times$ less than the CPU big cores.

These results support our selection of the three shell zones in Eq.~\ref{eq:therm-model} for hand temperature estimation as they exhibit the least amount of sensor noise.

\begin{figure*}[htbp]
    \centering
    \includegraphics[width=0.8\linewidth]{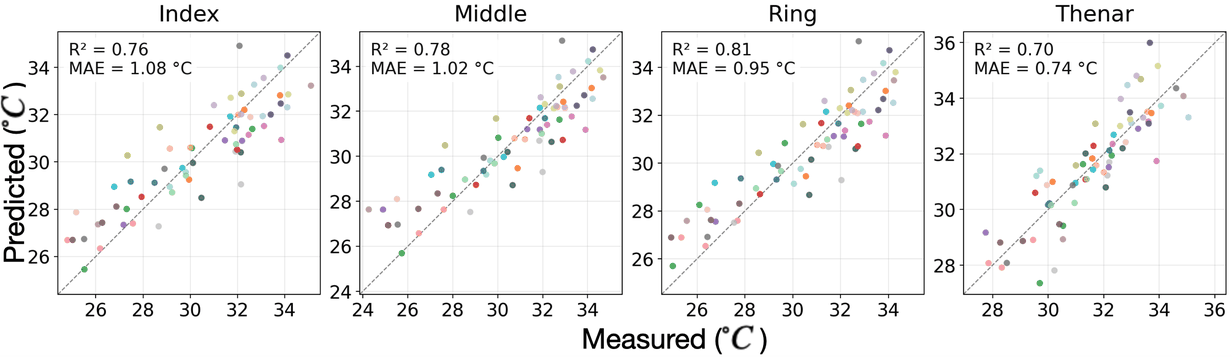}
    \caption{{\bf Regional hand temperature prediction.} Leave-one-user-out predicted vs.\ measured temperature for remaining four of the eight regions}
    \label{fig:hand-regions2}
\end{figure*}

\subsection{User experience survey}
\label{sec:user-study}

\begin{figure}[htbp]
\centering
\includegraphics[width=\linewidth]{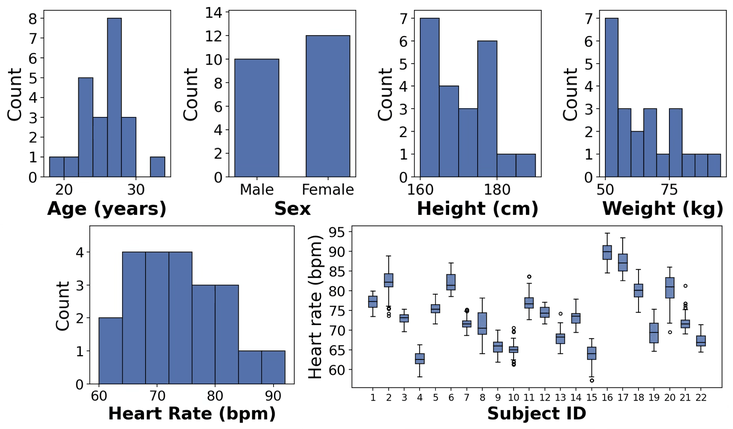}
\caption{\bf Participant demographics and resting heart rate distribution.}
\label{fig:demographics}
\Description{Bar charts of age, sex, height, and weight distributions, a histogram of mean heart rate, and box plots of per-participant heart rate.}
\end{figure}

\begin{figure}[t]
\centering
\includegraphics[width=\linewidth]{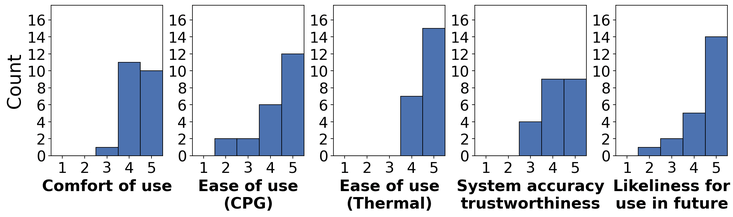}
\caption{User-experience survey.
}
\label{fig:survey}
\end{figure}
The questions in the survey are:
\squishenum
\item How comfortable was placing your hand on the tablet screen?
\item How easy is the tablet-based pulse measurement system to use?
\item How easy is the tablet-based temperature measurement system to use?
\item How confident are you in the accuracy of this system's measurements?
\item How likely would you be to use this system for health monitoring in the future?
\squishenumend

When participants were asked what they liked about the system, recurring themes centered on \textit{convenience} and \textit{accessibility}. Many participants noted that the system required no additional hardware beyond a tablet they already own. One participant said, \textit{``I already have the device so I don't need to book appointment at the health center. I can also test it whenever I feel uncomfortable.''} 

Another highlighted that \textit{``using it wouldn't require having a lot of other stuff around my house \ldots I think a lot of people have tablets so it would be accessible to a lot of people.''} 

Several participants valued the real-time visual feedback, noting that \textit{``the interface was great to visualize the different parts of my hand''} and that \textit{``we can see the trend in the real time.''}

\begin{table*}[t]
\centering
\caption{{Thermal zones exposed by each device. Used zones in the cross-device benchmark are the ones counted in Table~\ref{tab:devices}. Braces expand to one zone per index, e.g. \texttt{cpu-1-\{0..7\}-usr} denotes eight zones.}}
\label{tab:zone-list}
\footnotesize
\setlength{\tabcolsep}{4pt}
\renewcommand{\arraystretch}{1.1}
\begin{tabular}{@{}l l >{\raggedright\arraybackslash}p{0.74\textwidth}@{}}
\toprule
\textbf{Device} & \textbf{Status} & \textbf{Zone names} \\
\midrule
OnePlus Pad & Used (51) & \texttt{soc\_max, soc\_top, soc\_mm, cpu\_big\{1..6\}, cpu\_bigbig\{1..2\}, cpu\_little\{1..4\}, gpu\{1..2\}, apu\{1..4\}, dram\_ch\{0..3\}, md\{1..3\}, ap\_ntc, quiet\_ntc, flashlight\_ntc, pmic6363\_vio18, pmic6363\_vs1\_vs3, pmic6363\_bk3\_bk7, pmic6363\_vs2, pmic6373\_bk0, pmic6373\_ldo, pmic6373\_bk3\_bk7, pmic6373\_bk4\_bk8, pmic6338\_ts, consys, battery, mtk-battery, mtk-master-charger, mtk-slave-charger, mtk-mst-div-charger, mtk-slv-div-charger, charge\_pump\_temp, shell\_front, shell\_frame, shell\_back} \\
 & Not used (3) & \texttt{ltepa\_ntc, nrpa\_ntc, sub\_batt\_temp} \\
\midrule
OnePlus 8 Pro & Used (41) & \texttt{aoss0-usr, aoss-1-usr, cpu-0-\{0..3\}-usr, cpuss-\{0..1\}-usr, cpu-1-\{0..7\}-usr, gpuss-\{0..1\}-usr, cwlan-usr, video-usr, ddr-usr, q6-hvx-usr, camera-usr, cmpss-usr, npu-usr, modem-lte-sub6-pa\{1..2\}, modem-skin-usr, modem-ambient-usr, modem-\{0..1\}-usr, xo-pmx55-usr, pm8150\_tz, pm8150b\_tz, pm8150l\_tz, skin-therm-usr, bms, battery, shell\_front, shell\_frame, shell\_back} \\
 & Not used (52) & \texttt{gpuss-max-step, apc-\{0..1\}-max-step, pop-mem-step, cpu-0-\{0..3\}- and step, cpu-1-\{0..7\}-step, cwlan-step, video-step, ddr-step, q6-hvx-step, camera-step, cmpss-step, npu-step, modem-mmw\{0..3\}-usr, modem-mmw\{0..3\}-mod-usr, modem-wifi-usr, modem-streamer-usr, pm8150b-ibat-lvl\{0..1\}, pm8150b-vbat-lvl\{0..2\}, pm8150b-bcl-lvl\{0..2\}, pm8150l-vph-lvl\{0..2\}, pm8150l-bcl-lvl\{0..2\}, soc, conn-therm-usr, xo-therm-usr, mmw-pa1-usr, mmw-pa2-usr} \\
\midrule
Google Pixel 4 & Used (48) & \texttt{aoss0-usr, aoss-1-usr, cpu-0-\{0..3\}-usr, cpuss-\{0..1\}-usr, cpu-1-\{0..7\}-usr, gpuss-\{0..1\}-usr, cwlan-usr, video-usr, ddr-usr, q6-hvx-usr, camera-usr, cmpss-usr, npu-usr, mdm-core-usr, mdm-vec-usr, mdm-scl-usr, pop-mem-test, pm8150\_tz, pm8150b\_tz, pm8150l\_tz, s2mpg01\_tz, pa-therm, quiet-therm, xo-therm, btn-therm, rcam-therm, sdm-therm, sdm-therm-monitor, disp-therm, chg-therm, usbc-therm-adc, usbc-therm-monitor, charger, usb, maxfg, battery} \\
 & Not used (42) & \texttt{cpu-1-7-lowf, gpuss-0-lowf, camera-lowf, mdm-scl-lowf, gpuss-max-step, apc-\{0..1\}-max-step, pop-mem-step, npu-step, cpu-0-\{0..3\}-step, cpu-1-\{0..7\}-step, q6-hvx-step, lmh-dcvs-\{00..01\}, pm8150b-ibat-lvl\{0..1\}, pm8150b-vbat-lvl\{0..2\}, soc, airbrush-tmu, airbrush-ipu\{0..3\}, airbrush-tpu\{0..1\}, backup-charge, bcl-cycle, bcl-virt\{1..2\}, bcl-virt-monitor} \\
\bottomrule
\end{tabular}
\end{table*}

\begin{figure*}[h]
\centering
\includegraphics[width=\linewidth]{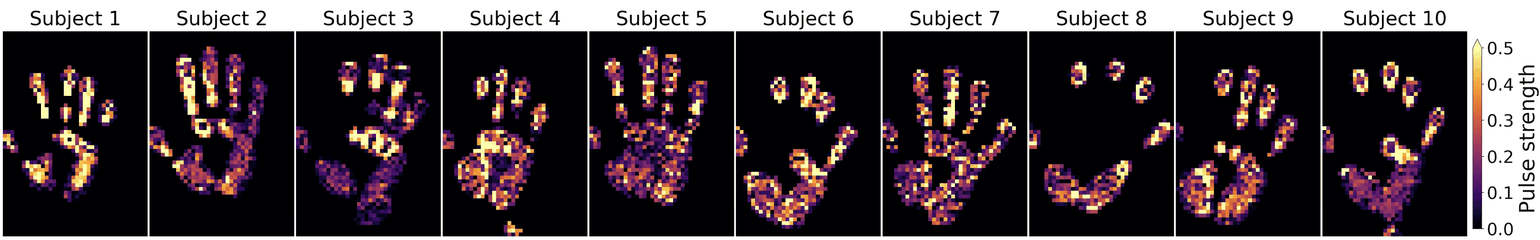}
\caption{Capacitive pulse strength image from all 10 subjects.}
\label{fig:all-cpg-image}
\end{figure*}

\begin{figure*}[t]
\centering
\includegraphics[width=\linewidth]{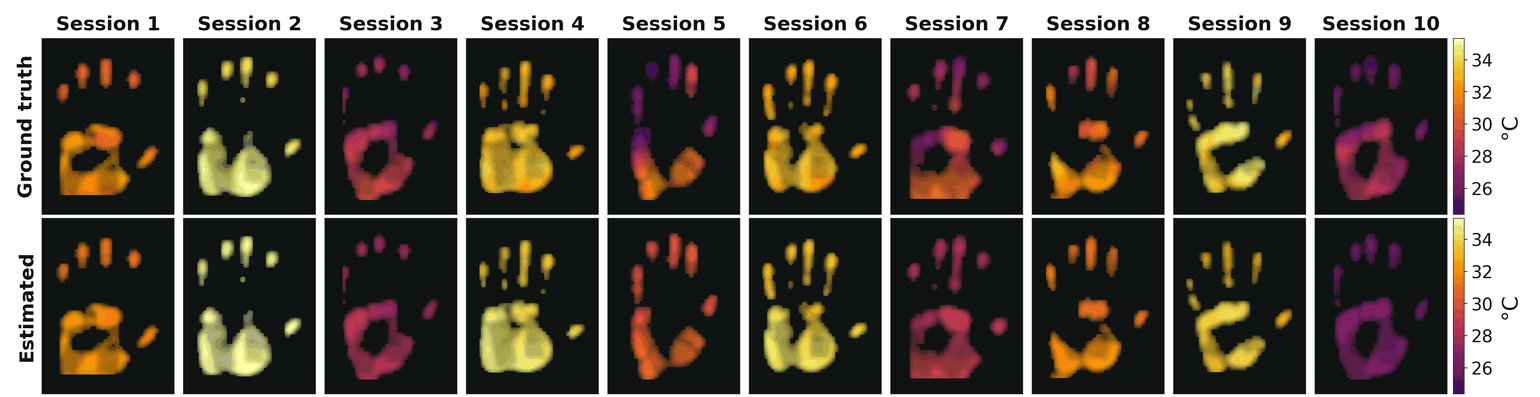}\par\vspace{4pt}
\includegraphics[width=\linewidth]{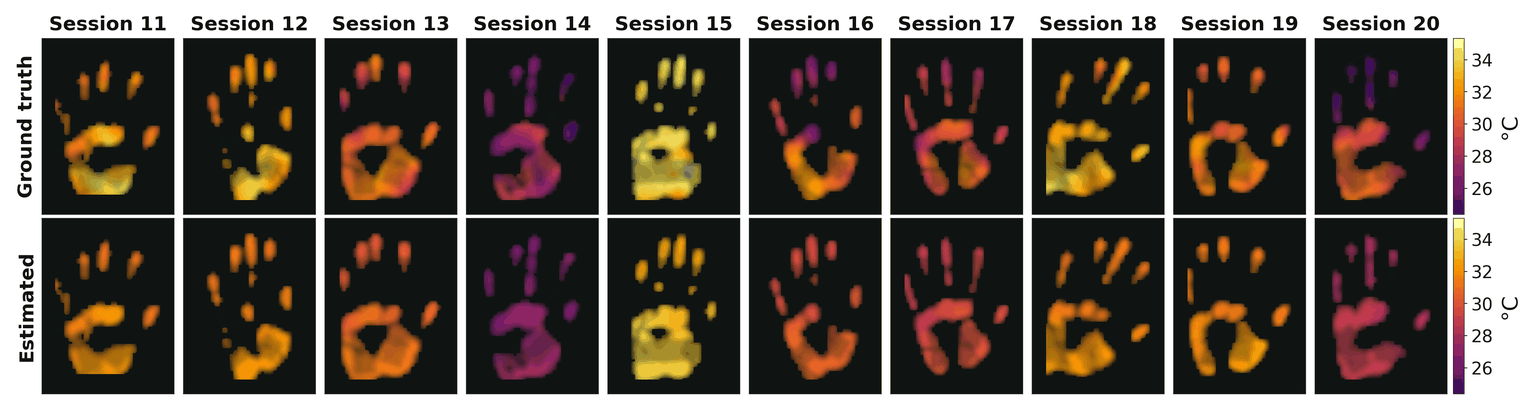}\par\vspace{4pt}
\includegraphics[width=\linewidth]{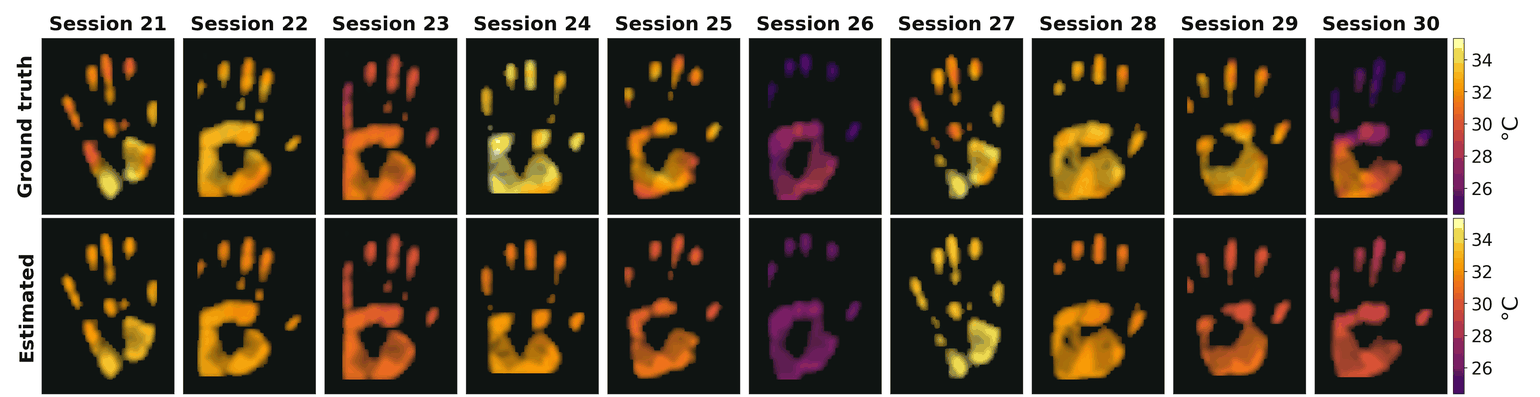}
\Description{Ground-truth and estimated hand temperature for sessions 1--30.}
\caption{Reconstructed thermal images of the hand from all 22 subjects (66 sessions).}
\label{fig:all-therm}
\end{figure*}

\begin{figure*}[t]
\ContinuedFloat
\centering
\includegraphics[width=\linewidth]{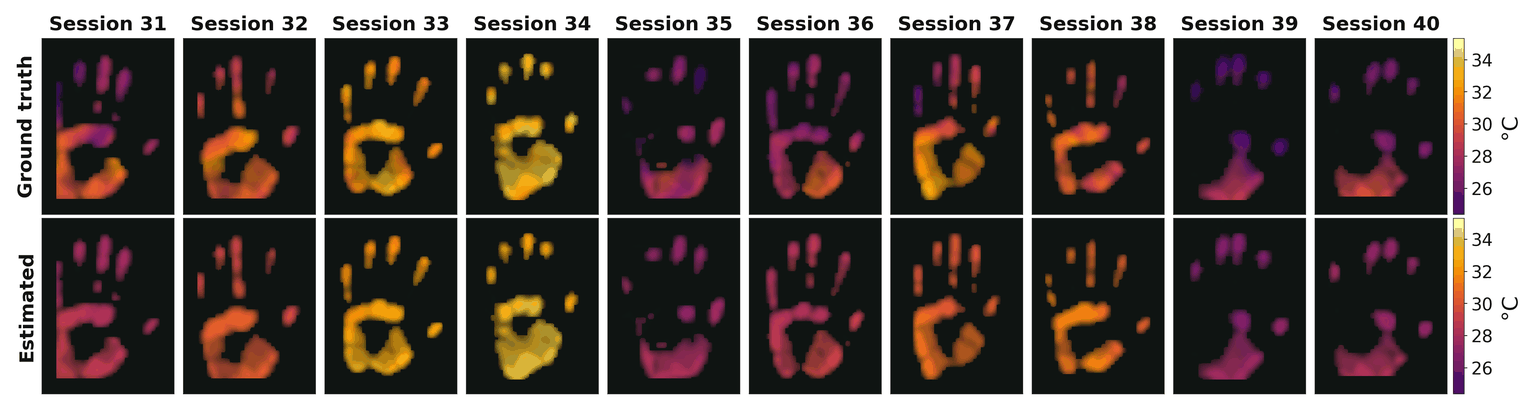}\par\vspace{4pt}
\includegraphics[width=\linewidth]{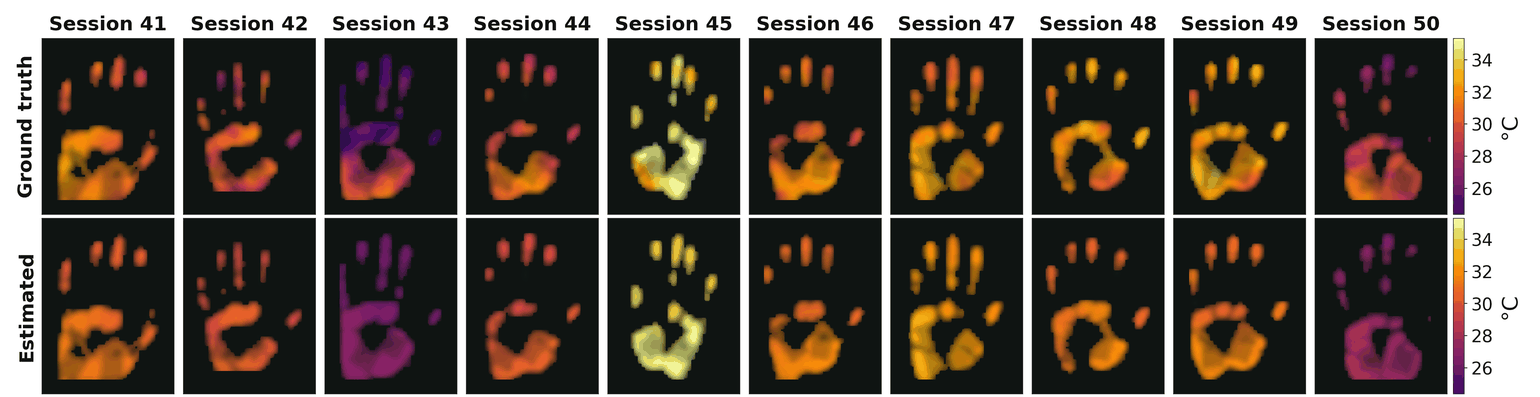}\par\vspace{4pt}
\includegraphics[width=\linewidth]{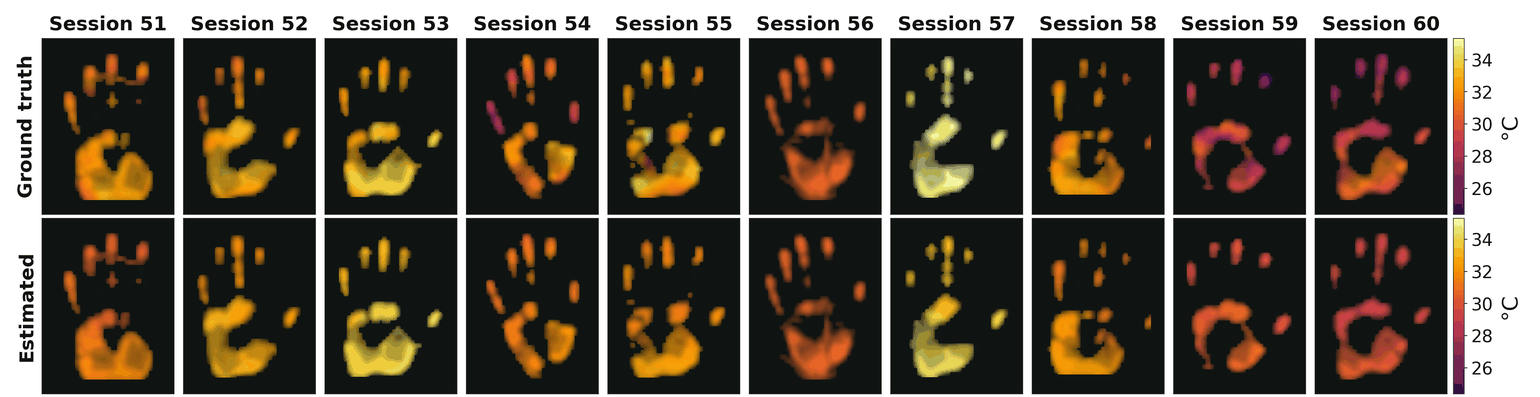}
\Description{Ground-truth and estimated hand temperature for sessions 31--60.}
\caption{Reconstructed thermal images of the hand from all 22 subjects (66 sessions), continued.}
\end{figure*}

\begin{figure*}[t]
\ContinuedFloat
\centering
\includegraphics[width=0.63\linewidth]{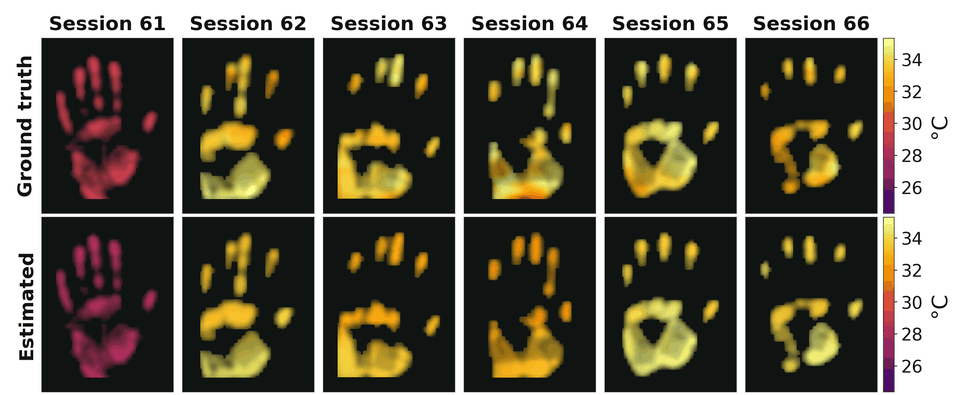}
\Description{Ground-truth and estimated hand temperature for sessions 61--66.}
\caption{Reconstructed thermal images of the hand from all 22 subjects (66 sessions), continued.}
\end{figure*}

\bibliographystyle{ACM-Reference-Format}
\bibliography{mybib}

\end{document}